%% file: main.tex
\documentclass[fleqn,usenatbib]{rasti}

\usepackage{newtxtext,newtxmath}
\usepackage[T1]{fontenc}
\usepackage{multirow}
\usepackage{booktabs}

\DeclareRobustCommand{\VAN}[3]{#2}
\let\VANthebibliography\thebibliography
\def\thebibliography{\DeclareRobustCommand{\VAN}[3]{##3}\VANthebibliography}

\usepackage{graphicx}	% Including figure files
\usepackage{amsmath}	% Advanced maths commands
\usepackage{longtable}	% Multi-page tables
\usepackage{placeins}	% Provides \FloatBarrier for appendix layout
\usepackage{caption}	% Provides \captionof for non-floating figure/table captions
\graphicspath{{./}{img/}}

\title[Eclipse Occurrence and Timing Uncertainties in the Context of Ariel]{Assessing Eclipse Occurrence and Timing Uncertainties for Ariel's Mission Candidate Sample: A Multi-Instrument Confirmation Strategy}

\author[Shen \& Edwards]{
Zoutong Shen$^{1}$ \&
Billy Edwards$^{2,3}$\thanks{E-mail: billy.edwards.16@ucl.ac.uk}
\\
$^{1}$Leiden Observatory, Leiden University, Netherlands\\
$^{2}$University College London, Gower Street, London, WC1E 6BT, UK\\
$^{3}$SRON, Space Research Organisation Netherlands, Niels Bohrweg 4, NL-2333 CA, Leiden, The Netherlands\\
}

\date{Accepted XXX. Received YYY; in original form ZZZ}

\pubyear{2026}

\begin{document}
\label{firstpage}
\pagerange{\pageref{firstpage}--\pageref{lastpage}}
\maketitle

% Abstract of the paper
\begin{abstract}
The Ariel Space Mission will characterise exoplanet atmospheres through transmission and emission spectroscopy for $\sim$1000 targets across four observational tiers. However, this strategy assumes eclipses occur and can be efficiently scheduled, raising two critical uncertainties: (1) geometric ambiguity questioning whether the occurrence of eclipses is guaranteed, and (2) eclipse timing uncertainties exceeding observation windows. We develop a Bayesian MCMC framework using Rayleigh-Exponential (RE) eccentricity priors tailored to the Ariel Mission Candidates (MCs, N=808) to quantify both uncertainties. Among them, we identify 439 systems with radial-velocity data and a catalogued circular orbit, whose timing uncertainties may be overestimated by the population prior, and flag these as lower-priority confirmation candidates. Our analysis identifies 104 geometrically ambiguous targets (12.9\%) with uncertain eclipse occurrence and 510 timing-ambiguous targets (73.8\% of high-confidence eclipsers) whose timing uncertainty exceeds eclipse duration. Among high-priority targets, defined as those requiring $N_{\rm int} \leq 10$ Ariel eclipse observations to reach an SNR of 5, 256 geometrically or timing-ambiguous candidates remain unconfirmed and warrant pre-mission follow-up. We evaluate TESS, CHEOPS, PLATO, and Pandora for their eclipse confirmation capability using instrument-specific response curves, noise models, and observing strategies. Of the 256, 154 (60\%) are confirmable by at least one instrument: Pandora can address all 154, CHEOPS 20 bright targets through dedicated proposals, PLATO 10 targets in its first long-duration field (LOPS2), and TESS archival data 4. A multi-instrument strategy combining archival data, targeted follow-up and survey photometry therefore offers a practical path to de-risking Ariel's eclipse scheduling before its 2031 launch.
\end{abstract}

% Include between one and six keywords.

%%%%%%%%%%%%%%%%%%%%%%%%%%%%%%%%%%%%%%%%%%%%%%%%%%%%%%%%%%%%%%%%%%
% SECTION 1: INTRODUCTION
%%%%%%%%%%%%%%%%%%%%%%%%%%%%%%%%%%%%%%%%%%%%%%%%%%%%%%%%%%%%%%%%%%
\section{Introduction}
\label{sec1}

In the age of exoplanet exploration, the number of confirmed exoplanets has grown rapidly thanks to advances in space-based and ground-based telescopes. As of March 2026, the NASA Exoplanet Archive \citep{christiansen_nasa_archive} lists 6138 confirmed exoplanets, 4514 of which were confirmed via the transit method. With the upcoming launch of PLATO \citep[PLAnetary Transits and Oscillations of stars;][]{rauer_plato_2025}, many more are expected to be detected and characterised \citep{2026arXiv260404818C}. These previous and upcoming missions have contributed significantly to the growing catalogue of exoplanets, enabling follow-up studies of their atmospheres to be conducted.

The first detection of an exoplanetary atmosphere using HST on HD209458b came in 2002, thus commencing the era of exoplanet atmospheric characterisation. Subsequent observations with HST and the Spitzer Space Telescope enabled the first measurements of thermal emission via secondary eclipse \citep{charbonneau2005,deming2005}, the first phase curve of a hot Jupiter \citep{knutson2007}, and the detection of escaping atmospheric gas \citep{vidalmadjar2003}. The installation of the Wide Field Camera 3 (WFC3) on HST in 2009 commenced the systematic studies of the 1.4~$\mu$m water band in both transmission and emission spectra \citep{deming2013}, leading to atmospheric detections in over a hundred planets and the identification of population-level trends on aerosol coverage, metallicity, and equilibrium temperature \citep{sing2016,tsiaras2018,mansfield2021,changeat_wfc3,edwards_wfc3}. Despite these advances, limited wavelength coverage and precision still left some properties' degeneracies unresolved. 

The launch of JWST in 2021 has further transformed the field. It provides high SNR spectra from hot Jupiters, which reveals what was previously unattainable, including patchy terminator clouds \citep{feinstein2023}, photochemically produced SO$_2$ \citep{tsai2023}, and the first detection of CO$_2$ \citep{jtec2023}. Simultaneous coverage of H$_2$O, CO, CO$_2$, and CH$_4$ signatures now enables direct constraints on metallicity and C/O ratios in giant planets \citep{bean2023,august2023,radica2023}. JWST has also extended atmospheric characterisation to smaller and cooler worlds, including the first compositional constraints on a sub-Neptune \citep{kempton2023} and dayside emission measurements of terrestrial planets \citep{greene2023,zieba2023,ducrot_trappist}. Together with ground-based high-resolution spectroscopy, these results mark both the power of current facilities and the need for a homogeneous, statistically meaningful survey of exoplanetary atmospheres.

Ariel has been selected as ESA’s M4 mission to fulfil this need for a large-scale atmospheric characterisation survey. It aims to observe around 1000 targets during its primary mission lifetime \citep{tinetti2018}, using transit and eclipse spectroscopy as well as undertaking some phase-curves \citep{charnay_ariel_pc}. Ariel will deliver a homogeneous catalogue of planetary spectra, enabling the extraction of chemical fingerprints of gases and condensates in planetary atmospheres, including elemental composition for the most favourable targets. It will also enable the study of thermal and scattering properties of atmospheres as planets orbit their host stars \citep{edwards_ariel_2022}.

\subsection{Ariel Mission and Observing Strategy}

To maximize the scientific return of Ariel and take full advantage of its unique characteristics, Ariel formulated a four-tiered approach, in which spectral bins of different widths are used such that the desired SNR for each tier is reached. \textbf{Tier 1} is a reconnaissance survey of $\sim$1000 planets using low spectral resolution observations in the VIS \& NIR ($R \sim 1$--3) with SNR $\sim$7. It aims to characterise cloud coverage ratio, determine hydrogen/helium retention in small planets, establish colour-colour diagram classifications, resolve degeneracies in the mass-radius relationship, and measure albedo, bulk temperature, and energy balance for a subsample. \textbf{Tier 2} conducts a deep survey of a selected subsample at higher spectral resolution ($R \sim 10$--50) in the VIS-IR range, investigating main atmospheric components for small planets, chemical abundances of trace gases, vertical and horizontal atmospheric thermal structure, cloud characterization, and constraints on elemental composition. \textbf{Tier 3} focuses on benchmark planets observed at Ariel's native resolution ($R \sim 20$--100) and requiring repeated observations to study weather and temporal variability, and obtain very detailed knowledge of planetary chemistry and atmospheric dynamics. \textbf{Tier 4} is designed for phase-curve observations and bespoke programs for targets of special scientific interest, investigating spatial variability and detailed observations \citep{tinetti_ariel_2021,edwards_updated_2019}.

While transits probe the atmospheric limb via transmission spectroscopy, they cannot directly measure thermal emission, dayside temperature or atmospheric temperature-pressure profile. Eclipses on the other hand complement this through emission spectroscopy. It is essential to constrain chemical abundances of emitting molecules, temperature-dependent density and thermal inversion.

For the science case of each tier, eclipse observations are necessary. For Tier 1 targets, albedo measurements cannot be achieved through transit observations alone and require eclipse photometry to constrain dayside emission. Tier 2 science objectives critically depend on eclipse spectroscopy to probe atmospheric thermal structure, measure chemical abundances through emission features, and enable comprehensive cloud characterization by combining transmission (transit) and emission (eclipse) spectra. For Tier 3 benchmark planets, repeated eclipse observations are necessary for detailed thermal structure mapping, precise atmospheric composition via emission spectroscopy, and monitoring of weather patterns and temporal variability. Tier 4 observations require full orbital phase curves including multiple eclipses to construct 3D atmospheric maps, characterise spatial variability, and constrain atmospheric dynamics and circulation patterns.

\subsection{The Eclipse Assumption and Observational Priorities}

In the Mission Candidate Sample \citep[MCS,][]{edwards_updated_2019,edwards_ariel_2022}, each planet is assigned to the highest tier whose SNR requirement can be met within a reasonable number of Ariel visits. We define $N_{\rm int}$ as the number of eclipse observations required to reach an SNR of 5 at the spectral resolution of the assigned tier, consistent with the 5$\sigma$ threshold we adopt for eclipse confirmation. It mainly depends on the modeled eclipse depth of the target and the expected precision of Ariel observations which are calculated using ArielRad \citep{mugnai_arielrad_2020}. However, it bears an underlying assumption that the transiting planet will have an observable eclipse. Orbital properties and uncertainties can prevent an eclipse from being observed. For example, a planet with high eccentricity and low inclination will have a low probability of having an observable eclipse even if it has a non-grazing transit. This is potentially detrimental for Ariel, especially for targets with small $N_{\rm int}$. These targets present a higher observation priority due to the presumed deep signal, so it is crucial for Ariel to confirm the eclipse occurrence and constrain the observation uncertainties as much as possible.

Currently, there is no systematic assessment of such uncertainties across the list of mission candidates (MCs). This work aims to fill this gap through method further discussed in Section~\ref{sec:methods}.

\subsection{Two Critical Uncertainties}

This paper examines two types of uncertainties: geometric uncertainties and timing uncertainties. When a planet has a transit but the occurrence of an eclipse remains uncertain, this is largely due to poor constraints on the eccentricity and argument of periastron. There are three possible cases: a full eclipse, a grazing eclipse through the edge of the stellar disk, and no eclipse at all. All of these can potentially occur for a transiting planet depending on its orbital properties, and the probability of each case is dependent on these properties and their uncertainties. A precise knowledge of the eccentricity is crucial in constraining eclipse occurrence. However, RV measurements from ground-based telescopes are either unavailable for many candidates, or the sparsity of measurements makes the derived eccentricity poorly constrained, particularly if the eccentricity is small. The community usually adopts the K13 model \citep{Kipping_2013} to construct a population-level prior for short-period exoplanet eccentricity. However, its simplicity compromises the accuracy of the derived eccentricity, especially for a dedicated group of candidates that largely consists of hot Jupiters (HJs) and shares a more distinct eccentricity distribution than the generic population, which might lead to incorrect assumptions about eclipse occurrence and other derived orbital properties.

The second kind of uncertainty addresses the precision of the observation window. The uncertainty of eclipse mid-time stems from the same orbital parameters, yet it has a different impact for Ariel. While geometric uncertainty raises the question of whether a planet is eclipsing, timing uncertainty asks when it can be observed. Note that this uncertainty can range from minutes to hours, and is especially important for short-period planets due to their shorter eclipse durations. If a planet's eclipse mid-time has an uncertainty greater than its actual eclipse duration, Ariel might miss the entire observation window, resulting in wasted telescope resources. This adds a burden to the already limited observation budget and introduces unpredictable scheduling difficulties. Timing uncertainty scales directly with eccentricity, which is why careful modelling of eccentricity is essential for constraining observable uncertainties.

We quantify these two types of uncertainties, identify those with high scientific priority while also bearing high observable uncertainties, and suggest follow-up observations by using pre-mission confirmation through multiple space-based instruments.

\subsection{Paper outline}

The paper is organised as follows: Section~\ref{sec:data} describes our data sources and sample selection. Section~\ref{sec:methods} presents the Bayesian framework for both geometric and timing uncertainty evaluation, alongside the multi-instrument eclipse confirmation framework, evaluating TESS, CHEOPS, Pandora, and PLATO for their follow-up capability and cross-instrument overlap. Section~\ref{sec:results} reports population-level statistics of the two categories of uncertainties, and the multi-instrument results to resolve these uncertainties. Section~\ref{sec:discussion} discusses implications for Ariel mission planning and coordination strategies.

%%%%%%%%%%%%%%%%%%%%%%%%%%%%%%%%%%%%%%%%%%%%%%%%%%%%%%%%%%%%%%%%%%
% SECTION 2: DATA
%%%%%%%%%%%%%%%%%%%%%%%%%%%%%%%%%%%%%%%%%%%%%%%%%%%%%%%%%%%%%%%%%%
\section{Data}
\label{sec:data}

\subsection{Ariel Mission Candidate Sample}

The catalogue of candidates for the Ariel mission is currently available via GitHub repository\footnote{\url{https://github.com/arielmission-space/Mission_Candidate_Sample}}. The catalogue consists of two groups of candidates: a list of the confirmed planets which are potential targets for the mission (808). These often have well-constrained eccentricity and argument of periastron from historical data. Their suitability for Ariel has been simulated through ArielRad \citep{mugnai_arielrad_2020}, determining the number of observations required to reach the desired SNR for each Tier. These are sourced from multiple space-based telescopes and are the main focus of this paper.

The second group are the TESS Planet Candidates (TPCs), which are, as the name suggests, planetary candidates from the TESS mission. These are yet to have published RV measurements, meaning their eccentricity and argument of periastron, along with many other parameters, are not constrained. There are currently 2046 TPCs in the latest update from 2025.

\subsubsection{Population Characteristics}

The MCS exhibits a strong bias toward giant planets in close-in orbits, reflecting both observational selection effects and the mission's scientific focus on atmospheric characterisation. As illustrated in Figure~\ref{fig:re_bin_coverage}, the mass-period distribution shows:

\textbf{Mass Distribution:} The sample is dominated by Jupiter-mass planets (100--1000~$M_{\oplus}$), which constitute the plurality of targets (N $\sim$ 400). Sub-Neptunes (10--30~$M_{\oplus}$) and Neptunes (30--100~$M_{\oplus}$) form substantial secondary populations (N $\sim$ 150 each), while super-Jupiters ($>$1000~$M_{\oplus}$) and super-Earths ($<$10~$M_{\oplus}$) are relatively scarce (N $<$ 100 each). This mass distribution reflects Ariel's emphasis on planets with deep, detectable atmospheric features accessible to its spectroscopic capabilities.

\textbf{Period Distribution:} The majority of targets occupy the ``hot'' regime (1--10 days; N $\sim$ 500), where high equilibrium temperatures and short orbital periods maximize atmospheric signal strength and observing efficiency. Warm planets (10--100 days) comprise a secondary population (N $\sim$ 200), while ultra-short period planets ($<$1 day) and temperate planets ($>$100 days) are significantly under-represented (N $<$ 50 each). This period bias reflects both transit detection efficiency for short-period planets and Ariel's mission design optimisation for targets requiring manageable integration times.

Although the Ariel team can deliberately add more smaller planets during the target selection process to avoid a bias in giant planets, which arises naturally from the definition of tier list, there is still a concentration in hot Jupiters. This concentration has direct implications for eccentricity distributions and eclipse occurrence probabilities, motivating our adoption of period- and mass-dependent priors (Section~\ref{sec:re_prior}) rather than universal population models.

%%%%%%%%%%%%%%%%%%%%%%%%%%%%%%%%%%%%%%%%%%%%%%%%%%%%%%%%%%%%%%%%%%
% SECTION 3: METHODOLOGY
%%%%%%%%%%%%%%%%%%%%%%%%%%%%%%%%%%%%%%%%%%%%%%%%%%%%%%%%%%%%%%%%%%
\section{Methodology}
\label{sec:methods}

\subsection{Overview}
\label{sec:method_overview}

We develop a Bayesian framework to assess two distinct types of observational uncertainties for Ariel target planets that impact mission scheduling and resource allocation. First, the \textbf{geometric uncertainty} quantifies the probability of eclipse occurrence through the impact parameter $b_{\rm occ}$, which depends on orbital eccentricity $e$, argument
 of periastron $\omega$, and inclination $i$. Second, the \textbf{timing uncertainty} characterises the precision of eclipse mid-time predictions, which determines scheduling feasibility for follow-up observations. Both uncertainties are derived from propagating orbital parameter uncertainties through MCMC sampling, enabling systematic identification of targets requiring pre-mission confirmation. Then we describe our multi-instrument approach for the proposed confirmation through archival and future missions. Section~\ref{sec:geometric_uncertainty} presents the geometric uncertainty framework, while Section~\ref{sec:timing_uncertainty} describes the timing uncertainty methodology. Section~\ref{sec:multiinstrument} outlines the multi-instrument eclipse confirmation strategy, evaluating TESS, CHEOPS, PLATO, and Pandora for their capability to resolve these uncertainties through targeted observations.

\subsection{MCMC Sampling Framework}
\label{sec:mcmc}

We use Markov Chain Monte Carlo (MCMC) sampling to generate posterior distributions of $b_{\rm occ}$ and derived eclipse observables for each target. For planets with measured eccentricity constraints, we sample from the reported posterior distributions.

\subsubsection{Prior Distributions}

We sampled four parameters: eccentricity $e$, argument of periastron $\omega$, cosine of inclination $\cos i$, and scaled semi-major axis $a/R_\star$. For $a/R_\star$, cos $i$, and $\omega$, we adopt asymmetric Gaussian priors based on catalogue values and uncertainties. Where the catalogue gives no uncertainty, we adopt $\sigma_{a/R_\star} = \max(0.05\,a/R_\star,\,0.1)$ (the 0.1 is a floor on the uncertainty, not on $a/R_\star$, which exceeds 2.2 for all targets) and $\sigma_{\cos i} = 0.01$ (${\approx}0.5^\circ$), while $\omega$ is uniform in $[0, 2\pi)$. For the eccentricity $e$, we impose a population-informed prior (discussed in Section~\ref{sec:beta_prior} and~\ref{sec:re_prior}) mixed with asymmetric Gaussian if data is available. Our orbital inputs are the values and uncertainties of $e$ and $\omega$ compiled in the MCS. Where the original analysis fitted $e\cos\omega$ and $e\sin\omega$, these are the derived $e$ and $\omega$; we sample them independently, so the $e$--$\omega$ covariance is not retained. Since the eclipse timing depends primarily on $e\cos\omega$, which such fits constrain directly, this makes our timing uncertainties conservative for those systems.

\subsubsection{Sampling Implementation}

We use the \texttt{emcee} affine-invariant ensemble sampler \citep{foreman-mackey_emcee_2013} with 32 walkers, 3000 total iterations with 500 steps burn-in. Acceptance rate is checked during the process.

Due to $b_{\rm occ}$'s sensitivity to eccentricity, we tested two models for the population prior: beta distribution (also referred to as K13 \citealt{Kipping_2013}) and Rayleigh-Exponential (RE) mixture model \citep{stevenson_rv-exoplanet_2025}.

\subsubsection{Beta Distribution (K13)}
\label{sec:beta_prior}

\citet{Kipping_2013} proposed a universal eccentricity prior based on the Beta distribution: $p(e) = {\rm Beta}(e \,|\, a=0.867, b=3.03)$. It is unimodal and peaks near 0 with a smooth tail. This model is renowned for its simplicity and ability to capture population level eccentricity distributions. However, it does not account for tidal dissipation effects that circularise orbits, and it tends to over-smooth near-zero eccentricity \citep{stevenson_rv-exoplanet_2025}. In addition, the sample size of known RV data has expanded significantly since its publication.

\subsubsection{Rayleigh-Exponential Model}
\label{sec:re_prior}

We adopt the Rayleigh-Exponential (RE) eccentricity prior framework developed by \citet{stevenson_rv-exoplanet_2025}, which models the eccentricity distribution as a mixture:

\begin{equation}
P_{\text{exp}}(e;\lambda) = \lambda \exp(-\lambda e), \qquad \forall\, e \ge 0
\end{equation}

\begin{equation}
C_{\text{exp}}(e;\lambda) = 1 - \exp(-\lambda e), \qquad \forall\, e \ge 0
\end{equation}

\begin{equation}
P_{\text{Ray}}(e;\sigma) = \frac{e}{\sigma^{2}} \exp\!\left(-\frac{e^{2}}{2\sigma^{2}}\right), \qquad \forall\, e \ge 0
\end{equation}

\begin{equation}
C_{\text{Ray}}(e;\sigma) = 1 - \exp\!\left(-\frac{e^{2}}{2\sigma^{2}}\right), \qquad \forall\, e \ge 0
\end{equation}

\noindent where $\sigma$, $\lambda$, and $\alpha$ are hyperparameters that depend on orbital period $P$ and planetary mass $M_p$. The Rayleigh component captures the impact that planet-planet scattering has on observed eccentricities, while the exponential term reflect the effects of tidal dissipation. \citet{stevenson_rv-exoplanet_2025} adjusted the CDF equation to address the previous problem claimed in K13 that the distribution would assign hyperbolic orbits a non-zero probability, at odds with signs of periodic planetary modulation in RV data:

\begin{equation}
C_{\text{RE}}(e) = \alpha \frac{C_{\text{exp}}(e)}{C_{\text{exp}}(1)} + (1 - \alpha) \frac{C_{\text{Ray}}(e)}{C_{\text{Ray}}(1)}
\end{equation}

Adopting eccentiPy \citep{stevenson_rv-exoplanet_2025}, we binned our planet sample into a physically-motivated $5\times4$ grid: 5 mass bins (Super-Earths $M_p < 10\,M_{\oplus}$, Sub-Neptunes 10--30$\,M_{\oplus}$, Neptunes 30--100$\,M_{\oplus}$, Jupiters 100--1000$\,M_{\oplus}$, Super-Jupiters $M_p > 1000\,M_{\oplus}$) and 4 period bins (Ultra-short $P < 1$ day, Hot 1--10 days, Warm 10--100 days, Temperate $P > 100$ days). These boundaries reflect distinct planet compositions and tidal evolution regimes. The fit uses only planets with a non-zero catalogued eccentricity ($N_{\rm pop}$ in Table~\ref{tab:re_bins}). We obtained fits for the 11 bins with $N_{\rm pop} \geq 4$, covering 799 targets (98.9\% of the sample). The remaining 9 targets fall in bins with $N_{\rm pop} < 4$ (eight ultra-short-period planets, including five Jupiters, and one temperate Neptune) and adopt global fallback values ($\alpha = 0.616$, $\lambda = 5.34$, $\sigma = 0.036$). The fitted hyperparameters are listed in Appendix~\ref{app:re_hyperparameters}.

Figure~\ref{fig:re_bin_coverage} visualizes the period--mass distribution of the Ariel targets.

\begin{figure}
\centering
\includegraphics[width=0.9\columnwidth]{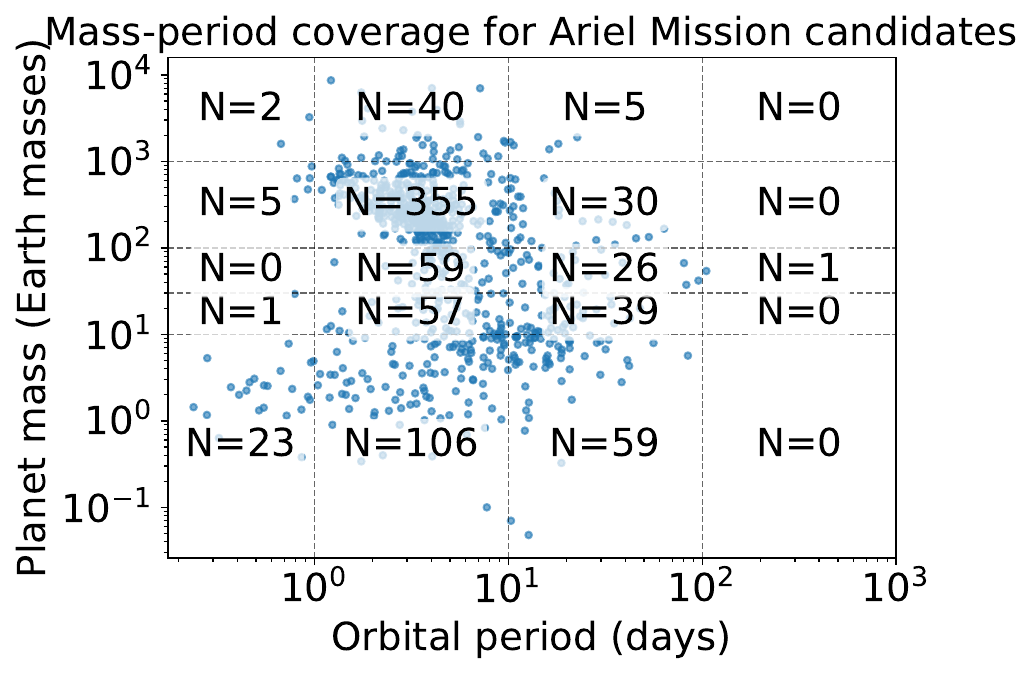}
\caption{Mass--period distribution of the 808 Ariel MCS targets. Dashed lines indicate the $5\times4$ bin boundaries used to fit the Rayleigh-Exponential (RE) eccentricity priors, separating planets by composition (mass) and tidal regime (period). Inset labels give the number of targets per bin; only planets with a non-zero catalogued eccentricity enter the fit ($N_{\rm pop}$, Table~\ref{tab:re_bins}), so bins with $N_{\rm pop} < 4$ use the global fallback.}
\label{fig:re_bin_coverage}
\end{figure}

\begin{figure}
\centering
\includegraphics[width=\columnwidth]{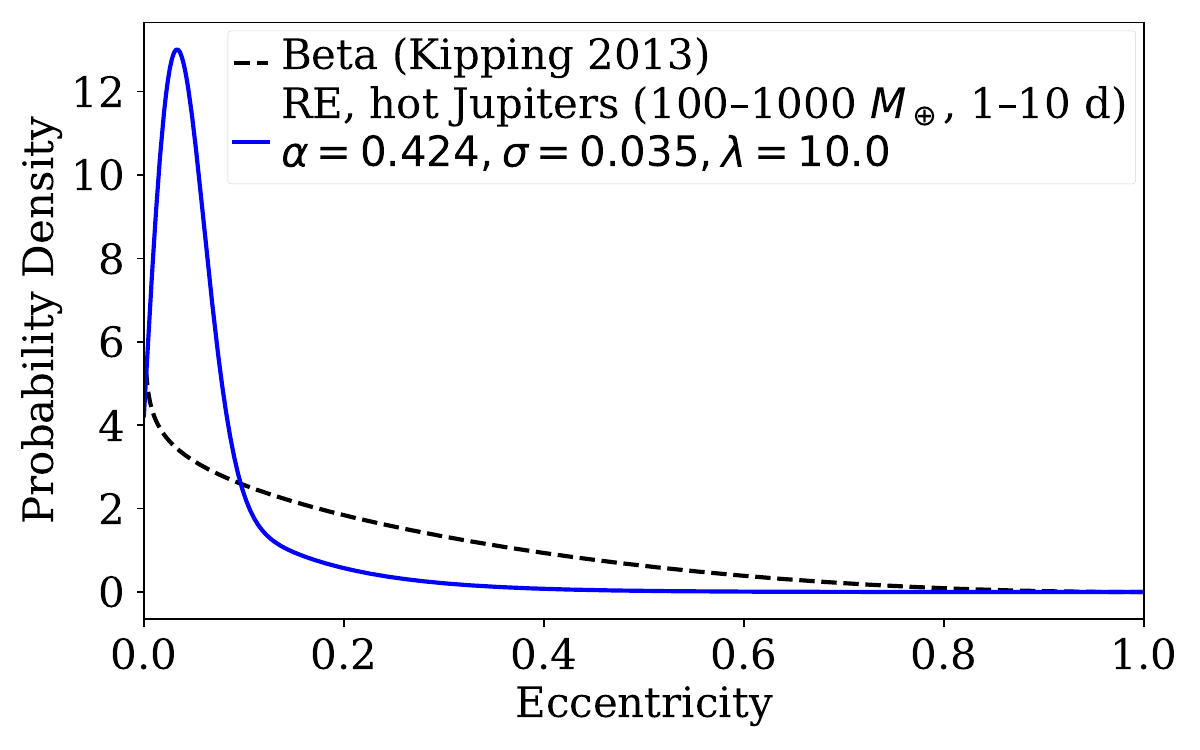}
\caption{Comparison of eccentricity prior models for hot Jupiter planets. The \citet{Kipping_2013} universal Beta distribution (black dashed line, $\alpha=0.867$, $\beta=3.03$) is shown alongside the Rayleigh-Exponential (RE) mixture model (blue solid line) calibrated for a representative mass-period bin (Jupiters 100--1000$\,M_{\oplus}$, Hot 1--10 days). The RE model accounts for both tidal circularization (exponential component) and dynamical excitation (Rayleigh component), providing a more physically motivated prior for eclipse probability calculations.}
\label{fig:prior_comparison}
\end{figure}

Figure~\ref{fig:prior_comparison} compares the fitted RE prior with the K13 Beta distribution for the most populated bin (hot Jupiters). We adopted the RE model for all subsequent analysis. The discussion of the model performance comparison will be presented in Section~\ref{sec:ecc_comparison}.

\subsubsection{Identification of RV-Confirmed Circular Orbits}
\label{sec:rv_circular}

Among the 808 Ariel targets, 505 have a cataloged eccentricity of exactly zero. Of these, 439 have a cataloged RV semi-amplitude but no eccentricity uncertainty---suggesting that the discovery teams found no evidence for a non-circular orbit and manually fixed $e = 0$. For these systems, the catalog value $e = 0$ reflects ``no strong evidence for eccentricity'' rather than a measurement of true circularity; applying the RE population prior therefore likely overestimates their timing uncertainty.

We apply the RE population prior uniformly to all 808 targets, preserving a homogeneous treatment across the sample. However, we flag these 439 systems as lower-priority confirmation candidates, since their timing uncertainties under the population prior are likely conservative. Table~\ref{tab:rv_circular_categories} summarizes the system classification, and targets carrying this flag are marked with a dagger ($\dagger$) in the feasibility tables (Appendix~\ref{app:feasible_full}).

\begin{table}
\centering
\caption{Eccentricity input categories for the 808 Ariel targets. All systems receive the RE population prior; where a catalogue uncertainty $\sigma_e$ exists, the catalogued value enters the MCMC as an additional asymmetric-Gaussian term. The rv\_circular flag marks systems whose timing uncertainty may be overestimated by the population prior.}
\label{tab:rv_circular_categories}
\begin{tabular}{lrl}
\hline
Category & Count & Flag \\
\hline
$e_{\rm cat} = 0$, RV amplitude available, no $\sigma_e$ & 439 & rv\_circular \\
$e_{\rm cat} = 0$, with $\sigma_e$ & 7 & --- \\
$e_{\rm cat} = 0$, no RV amplitude, no $\sigma_e$ & 59 & --- \\
$e_{\rm cat} > 0$ (all with $\sigma_e$) & 303 & --- \\
\hline
\end{tabular}
\end{table}

\subsection{Geometric Uncertainty: Eclipse Occurrence Probability}
\label{sec:geometric_uncertainty}

\subsubsection{Impact Parameter Formalism}
\label{sec:eclipse_geom}

The occurrence of an eclipse depends on whether the planet passes behind the stellar disk as seen from Earth. This geometry is characterised by the eclipse impact parameter $b_{\rm occ}$, defined as the projected distance between the planet's center and the stellar center at superior conjunction, normalized by the stellar radius \citep{winn_transits_2014}:

\begin{equation}
b_{\rm occ} = \frac{a \cos i}{R_\star} \times \frac{1 - e^2}{1 - e \sin \omega}
\label{eq:bocc}
\end{equation}

\noindent where $a$ is the semi-major axis, $i$ is the orbital inclination, $R_\star$ is the stellar radius, $e$ is the eccentricity, and $\omega$ is the argument of periastron.

For a population of transiting planets, eclipse is not guaranteed due to the dependence on $e$ and $\omega$. With a non-zero eccentricity, the value of $b_{\rm occ}$ can vary significantly from $b_{\rm tra}$. Depending on how much of the planet is passing behind the star, we define three regimes, which are illustrated in Figure~\ref{fig:regime_posteriors}:

\begin{itemize}
\item \textbf{True eclipse}: $|b_{\rm occ}| < 1 - k$, where $k = R_p/R_\star$ is the planet-to-star radius ratio. The planet is fully occulted by the stellar disk.
\item \textbf{Grazing eclipse}: $1-k \leq |b_{\rm occ}| \leq 1+k$. The planet is partially occulted, producing a reduced eclipse depth.
\item \textbf{No eclipse}: $|b_{\rm occ}| > 1+k$. The planet passes above or below the stellar disk.
\end{itemize}

\subsubsection{Regime Classification}
\label{sec:regime}

\begin{figure*}
\centering
\includegraphics[width=\textwidth]{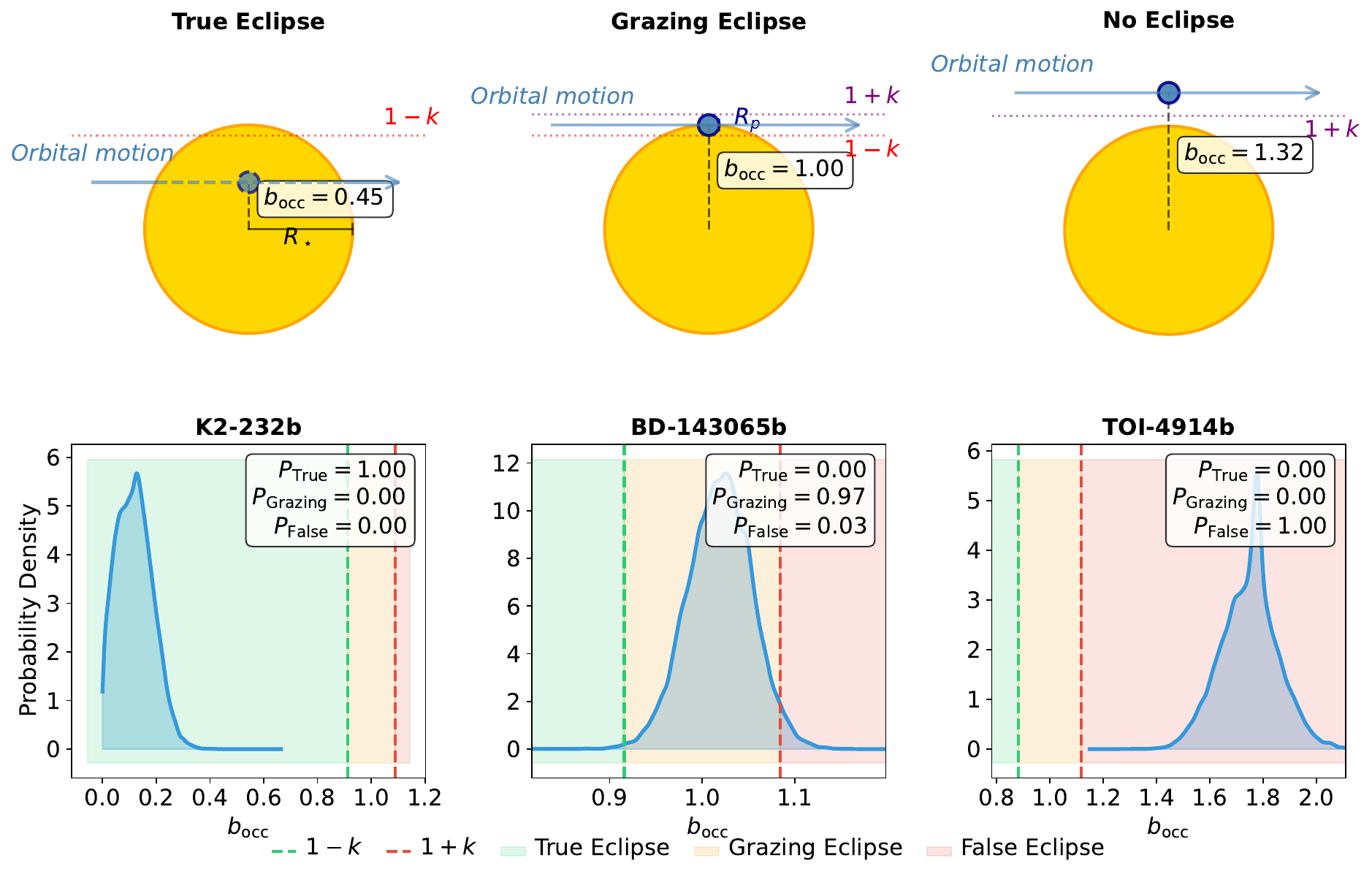}
\caption{Eclipse geometry formalism and regime classification. \textbf{Top row:} Schematic illustrations of the three eclipse regimes showing the planet's position (blue circle, radius $R_p = kR_\star$) relative to the stellar disk (gold circle, radius $R_\star$) at superior conjunction. The impact parameter $b_{\rm occ}$ determines the regime: true eclipse ($|b_{\rm occ}| < 1-k$), grazing eclipse ($1-k \leq |b_{\rm occ}| \leq 1+k$), or no eclipse ($|b_{\rm occ}| > 1+k$). Planet trajectory (blue arrow) shows orbital motion perpendicular to line of sight. \textbf{Bottom row:} Posterior distributions of $|b_{\rm occ}|$ for representative targets from each category, showing the probability density derived from MCMC sampling. Colored shaded regions indicate regime boundaries; vertical dashed lines mark $1-k$ (green) and $1+k$ (red). Inset probabilities show the posterior fraction in each regime.}
\label{fig:regime_posteriors}
\end{figure*}

For each target, we classify the 100,000 posterior samples of $b_{\rm occ}$ into the three eclipse regimes defined in Section~\ref{sec:eclipse_geom}. The posterior probability of each regime is computed as the fraction of samples falling within each regime's boundaries. Figure~\ref{fig:regime_posteriors} illustrates representative examples from each category: a true eclipse case (K2-232b, $P_{\rm true} = 1.00$), a grazing eclipse candidate (WASP-34b, $P_{\rm grazing} = 0.97$), and a false eclipse case (TOI-4914b, $P_{\rm false} = 1.00$).

\begin{align}
P({\rm true}) &= \frac{1}{N} \sum_{i=1}^{N} \mathbb{1}(|b_{\rm occ,i}| < 1-k) \label{eq:p_true}\\
P({\rm grazing}) &= \frac{1}{N} \sum_{i=1}^{N} \mathbb{1}(1-k \leq |b_{\rm occ,i}| \leq 1+k) \label{eq:p_graze}\\
P({\rm false}) &= \frac{1}{N} \sum_{i=1}^{N} \mathbb{1}(|b_{\rm occ,i}| > 1+k) \label{eq:p_false}
\end{align}

\noindent where $\mathbb{1}(\cdot)$ is the indicator function and $N = 100,000$ is the number of posterior samples.

We define an ``ambiguous'' target as one for which the eclipse occurrence is uncertain within observational relevance:

\begin{equation}
0.1 < P({\rm grazing}) + P({\rm false}) < 0.9
\label{eq:ambiguous}
\end{equation}

We define a ''high-confidence'' target as one for which the eclipse occurrence is almost certain:
\begin{equation}
P({\rm true})  \geq 0.9
\label{eq:high_confidence}
\end{equation}

\subsection{Timing Uncertainty: Eclipse mid-time Prediction}
\label{sec:timing_uncertainty}

\subsubsection{Eclipse Timing Formalism}
\label{sec:timing}

To first order in $e$ \citep{winn_transits_2014}:

\begin{equation}
 \Delta t_c \approx \frac{P}{2} \left[ 1 + \frac{4}{\pi}\, e \cos \omega \right] ,
 \label{eq:delta_t}
\end{equation}

\noindent where $P$ is the orbital period, $e$ is the eccentricity, and $\omega$ is the argument of periastron.

Equation~\ref{eq:delta_t} is the low-eccentricity expansion and illustrates the dependence on $e\cos\omega$; in our propagation we compute the time between the two conjunctions exactly for each posterior sample, converting the true anomalies at transit ($f = \pi/2 - \omega$) and eclipse ($f = 3\pi/2 - \omega$) to mean anomalies via Kepler's equation. We propagate the transit-mid-time and period uncertainties through the MCMC samples to obtain the eclipse timing uncertainty. This timing uncertainty is a key driver of scheduling feasibility for follow-up observations. The eclipse mid-time is computed for each posterior sample, accounting for the correlation between eccentricity and argument of periastron. The resulting distribution captures the full uncertainty in eclipse phase prediction.

\subsubsection{High-Uncertainty Candidate Definition}
\label{sec:timing_criteria}

For targets with confirmed eclipse occurrence ($P_{\rm true} > 0.9$), timing uncertainty becomes the critical factor for efficient Ariel scheduling. We define a ``timing-ambiguous'' target as one whose combined timing uncertainty (sum of upper and lower error bars) exceeds the eclipse duration:

\begin{equation}
\sigma_T^{\rm upper} + \sigma_T^{\rm lower} > t_{\rm E14}
\label{eq:timing_ambiguous}
\end{equation}

\noindent where $t_{\rm E14}$ is the eclipse duration (from first to fourth contact). This criterion ensures that the eclipse window is sufficiently well-constrained for Ariel's scheduling requirements. Targets failing this criterion require pre-mission timing refinement through additional eclipse observations to reduce the uncertainty and enable efficient mission planning. The reference epoch is the catalogued transit mid-time $T_0$ of the MCS\footnote{\url{https://github.com/arielmission-space/Mission_Candidate_Sample}}, and $\sigma_T$ refers to the eclipse immediately following it. $\sigma_T$ therefore quantifies the uncertainty of the eclipse time \emph{relative to the transit ephemeris}; the linear-ephemeris drift accumulated by Ariel's operations, which the ExoClock project is dedicated to minimising \citep{kokori_exoclock}, adds in quadrature, so our values are lower limits on the absolute eclipse-time uncertainty at the Ariel epoch.

%%%%%%%%%%%%%%%%%%%%%%%%%%%%%%%%%%%%%%%%%%%%%%%%%%%%%%%%%%%%%%%%%%
% SECTION 3 (continued): MULTI-INSTRUMENT METHODOLOGY
%%%%%%%%%%%%%%%%%%%%%%%%%%%%%%%%%%%%%%%%%%%%%%%%%%%%%%%%%%%%%%%%%%

\subsection{Multi-Instrument Eclipse Confirmation Framework}
\label{sec:multiinstrument}

Having established the framework for identifying potential ambiguous targets from two types of uncertainties, the following section describes our methodology for evaluating whether archival, current, and future missions before the launching of Ariel can help resolve these uncertainties by eclipse detection as pre-mission confirmation. 

In order to confirm the potential eclipses for ambiguous eclipsers, we evaluate the feasibility of current and future missions to detect the eclipse signals. We focus on four facilities: TESS, CHEOPS, Pandora and PLATO. In the following sections, we will first present a cohesive framework to evaluate the detectability of eclipses regarding each instrument, then generate the final coverage and list of targets that can be confirmed by each mission.

\subsubsection{Eclipse Depth Calculation Framework}
\label{sec:depth_framework}

Eclipse depth is the first step we consider in the framework. Depending on bandpass, the expected eclipse depth can vary significantly between instruments. We adopt a unified framework applicable to all instruments, where only the response curve $R(\lambda)$ and noise model differ between facilities.

\subsubsection{Temperature Models}

The eclipse depth is dependent on planetary temperature. We consider two limiting cases for planetary heat redistribution \citep{cowan_climate_2011}:

\begin{itemize}
\item \textbf{Full redistribution} ($T_{\rm eq}$): efficient heat transport over the whole planet.
\item \textbf{Dayside redistribution} ($T_{\rm day}$): heat redistributed over the dayside only, with no transport to the nightside.
\end{itemize}

\noindent Both follow from
\begin{equation}
T_{\rm p} = T_\star \left(\frac{R_\star}{a}\right)^{1/2} \left[f\,(1 - A_B)\right]^{1/4},
\label{eq:t_day}
\end{equation}
\noindent with $f = 1/4$ for $T_{\rm eq}$ and $f = 1/2$ for $T_{\rm day}$, so that $T_{\rm day} = 2^{1/4}\,T_{\rm eq} \approx 1.19\,T_{\rm eq}$ \citep{cowan_climate_2011}. We adopt a Bond albedo $A_B = 0$ throughout. The instantaneous-reradiation limit ($f = 2/3$) would raise $T_{\rm day}$ by a further ${\sim}7$\%, and a non-zero $A_B$ would lower both temperatures by $(1-A_B)^{1/4}$.

\noindent We validate this framework by cross-matching our predicted eclipse depths against 14 published optical-band measurements from TESS, CHEOPS, Kepler and ground-based facilities (see Appendix~\ref{app:depth_validation}). The $T_{\rm day}$ model yields a median predicted-to-observed ratio of 1.06 with 9 of 14 targets agreeing within a factor of two, whereas $T_{\rm eq}$ systematically underpredicts by ${\sim}2\times$ (median ratio 0.51, 6/14 within a factor of two). In particular, $T_{\rm day}$ reproduces the measured depths of MASCARA-1b, TOI-1431b, WASP-189b, WASP-18b and WASP-19b to within 20\%. We therefore adopt $T_{\rm day}$ as our fiducial model throughout the multi-instrument analysis, noting that it provides an optimistic upper bound on eclipse detectability; the $T_{\rm eq}$ model can be treated as the conservative lower bound.

\subsubsection{Thermal Emission Depth}

The thermal component of the eclipse depth is computed by integrating the planet and stellar Planck functions weighted by the instrument response curve:

\begin{equation}
\delta_{\rm therm} = \left(\frac{R_p}{R_\star}\right)^2 \times \frac{\displaystyle\int_{\lambda_{\rm min}}^{\lambda_{\rm max}} B_\lambda(T_p, \lambda) \, R(\lambda) \, {\rm d}\lambda}{\displaystyle\int_{\lambda_{\rm min}}^{\lambda_{\rm max}} B_\lambda(T_\star, \lambda) \, R(\lambda) \, {\rm d}\lambda}
\label{eq:thermal_depth}
\end{equation}

\noindent where $B_\lambda(T, \lambda)$ is the Planck function at temperature $T$ and wavelength $\lambda$, $R(\lambda)$ is the instrument's combined response curve (throughput $\times$ quantum efficiency), and $[\lambda_{\rm min}, \lambda_{\rm max}]$ defines the instrument bandpass \citep{winn_transits_2014}.

We use official or community-validated response curves for each instrument:

\begin{itemize}
\item \textbf{TESS}: Official v2.0 response curve from \citet{vanderspek_tess_2020}.
\item \textbf{CHEOPS}: Response curve from \texttt{pycheops} \citep{maxted_pycheops_2022}.
\item \textbf{Pandora}: Response curve from \texttt{pandorasat} \citep{quintana_pandora_2024}, covering the NIRDA near-infrared channel (0.8--1.6~$\mu$m).
\item \textbf{PLATO}: Normalised spectral response from \citet{jannsen_platosim_2024}.
\end{itemize}

\begin{figure}
\centering
\includegraphics[width=\columnwidth]{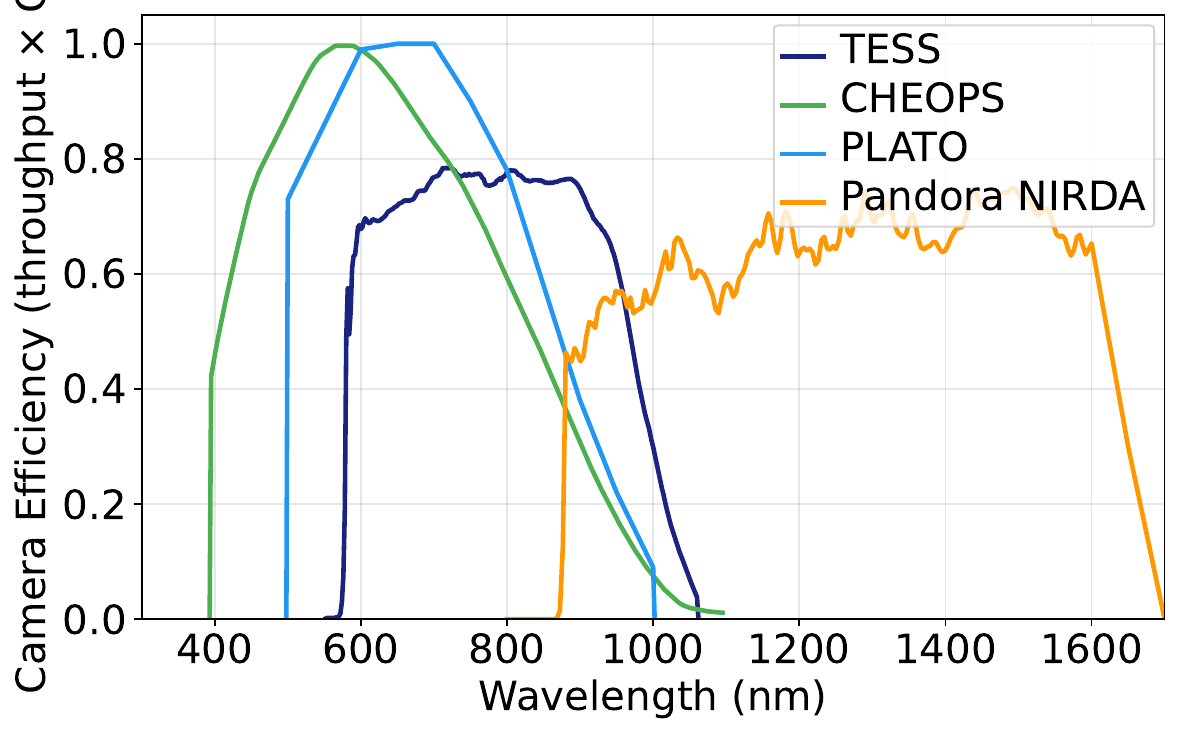}
\caption{Combined instrument response curves (throughput $\times$ quantum efficiency) for the four instruments used in this study. TESS (dark blue), CHEOPS (green), and PLATO (light blue) operate at visible wavelengths with overlapping bandpasses, while Pandora NIRDA (orange) extends into the near-infrared. The PLATO curve is from \citet{jannsen_platosim_2024}; see Table~\ref{tab:instrument_comparison} for all response curve sources.}
\label{fig:response_curves}
\end{figure}

\noindent Figure~\ref{fig:response_curves} compares the combined response curves for all four instruments. The three visible-band instruments (TESS, CHEOPS, PLATO) overlap in the 0.5--1.0~$\mu$m region but differ in their blue and red cutoffs, while Pandora's NIRDA channel extends into the near-infrared (0.8--1.6~$\mu$m) where the planet-to-star thermal contrast is most favourable for hot Jupiters.

\subsubsection{Reflected Light Depth}

The reflected-light component arises from stellar photons scattered by the planetary atmosphere or surface. This is extremely crucial for instruments like TESS which operates at visible wavelengths. The reflected light depth is related to Albedo and geometric configuration of the system:

\begin{equation}
\delta_{\rm refl} = A_g \left(\frac{R_p}{a}\right)^2 = A_g \left(\frac{R_p/R_\star}{a/R_\star}\right)^2
\label{eq:reflected_depth}
\end{equation}

\noindent where $A_g$ is the geometric albedo (we adopt $A_g = 0.1$ as a conservative estimation), $R_p$ is the planetary radius, and $a$ is the semi-major axis. For hot Jupiters at visible wavelengths, reflected light typically contributes $\sim$10--50~ppm depending on albedo. In the near-infrared (e.g., Pandora's $J$-band), reflected light generally becomes negligible compared to the thermal emission.

\subsubsection{Total Eclipse Depth}

The observable eclipse depth is the sum of thermal and reflected components:

\begin{equation}
\delta_{\rm total} = \delta_{\rm therm} + \delta_{\rm refl}
\label{eq:total_depth}
\end{equation}

\noindent expressed in parts per million (ppm). Equation~\ref{eq:total_depth} is evaluated separately for each instrument using its specific response curve $R(\lambda)$ and for both temperature models ($T_{\rm eq}$ and $T_{\rm day}$), providing upper and lower bounds on the expected signal.

\subsubsection{Detectability and Feasibility Criteria}

\begin{figure}
\centering
\includegraphics[width=\columnwidth]{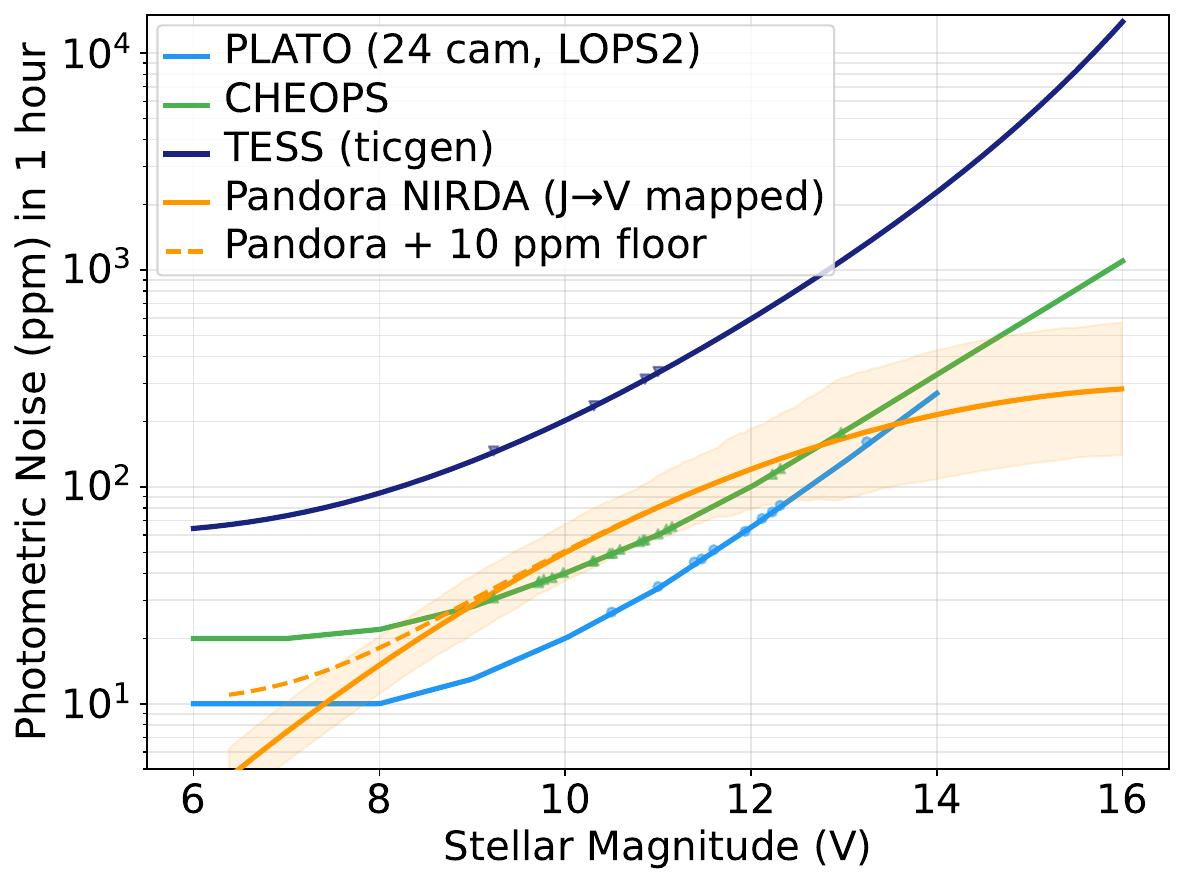}
\caption{Illustrative photometric noise comparison for the four instruments, shown as noise (ppm) in 1 hour of integration versus stellar $V$ magnitude. The TESS curve is the ticgen polynomial \citep{barclay_tessgi_2017}, shown for reference; our actual TESS analysis uses empirical per-target CDPP from the SPOC pipeline (Section~\ref{sec:tess}). CHEOPS and PLATO curves are digitized from \citet{cabrera_plato_2021} for a G0V star; PLATO is shown only within its digitized range ($V = 6$--14), for reference; our actual PLATO analysis uses per-target noise from tPIC2.2 (Section~\ref{sec:plato}). Pandora operates in the near-infrared ($J$-band); its noise is computed from our NIRDA model (Section~\ref{sec:pandora}) using each host star's $J$ magnitude and mapped to the $V$-magnitude axis using catalog photometry, enabling direct comparison with the visible-band instruments. The solid Pandora curve includes no systematic noise floor and is therefore optimistic for $V \lesssim 8$; the dashed curve adds a 10\,ppm\,hr$^{1/2}$ floor in quadrature (see Section~\ref{sec:pandora}).}
\label{fig:noise_comparison}
\end{figure}

The detectability of an eclipse depends on the ratio of the eclipse depth $\delta$ to the instrument-specific photometric noise $\sigma$, which varies by orders of magnitude across facilities (Fig.~\ref{fig:noise_comparison}; Table~\ref{tab:instrument_comparison}). The noise models differ fundamentally between instruments: TESS uses empirical per-target Combined Differential Photometric Precision (CDPP) measurements from the SPOC pipeline \citep{twicken_2025}, CHEOPS adopts the performance curve of \citet{cabrera_plato_2021}, PLATO uses per-target noise from the PLATO Input Catalogue \citep{2026arXiv260403369M}, while Pandora requires a full numerical noise budget (Section~\ref{sec:pandora}).

For survey instruments with known observation baselines (TESS, PLATO), we report the total stacked signal-to-noise ratio (SNR) across all available observations. For single-target instruments where the number of allocated observations is not predetermined (CHEOPS, Pandora), we instead report the number of independent eclipse observations $N_{\rm obs}$ required to reach a 5$\sigma$ detection:

\begin{equation}
N_{\rm obs} = \left(\frac{{\rm SNR}_{\rm target}}{{\rm SNR}_{\rm single}}\right)^2
\label{eq:n_obs}
\end{equation}

\noindent where ${\rm SNR}_{\rm single}$ is the single-eclipse detection SNR and ${\rm SNR}_{\rm target} = 5$, assuming SNR scales as $\sqrt{N}$ for uncorrelated observations. We adopt the following feasibility thresholds: total stacked SNR $\geq 5$ for survey instruments, and $N_{\rm obs} \leq 20$ for single-target instruments. Throughout this analysis, we report results using the $T_{\rm day}$ (dayside-redistribution) model, which provides an optimistic but physically motivated upper bound on eclipse detectability for tidally locked hot Jupiters.

\input{tables/Instrument_Comparison.tex}

\subsubsection{TESS}
\label{sec:tess}

TESS \citep{ricker_tess_2015} is designed to detect transiting planets around the nearest, brightest stars. The TESS instrument consists of four wide-field CCD cameras that can image a region of the sky measuring $24^{\circ} \times 96^{\circ}$. The cameras are used to measure the brightness of $\sim$15,000--20,000 stars every two minutes for periods of at least 27 and up to 356 days. Simultaneously, full-frame images (FFIs) of all cameras are collected continuously, at a cadence of 30\,min in the prime mission, 10\,min in the first extended mission, and 200\,s since the second extended mission. It was launched in 2018 and has covered to sector 97 as of February 2026. It is in its second extended mission, and will operate beyond 2026.

TESS applies a ``stare and step'' observation strategy which covered ${\sim}85$\% of the sky during its prime mission; with the extended missions, coverage now approaches the full sky (${\sim}99$\%). Currently the lightcurve data and noise performance data per-sector are available for public use. Among the 808 MCs for Ariel, there is a 100\% coverage by TESS. We adopted the response curve for TESS from the official v2.0 from \citet{vanderspek_tess_2020}, which covers 0.57--1.06~$\mu$m. For the noise model for TESS, we downloaded the CDPP file from the SPOC pipeline \citep{twicken_2025}.

Since TESS is almost archival, we calculated the total number of eclipses needed per target, and then compared the actual number of eclipses observed by TESS to see whether the target has a potential eclipse detection.

\subsubsection{CHEOPS}
\label{sec:cheops}

The CHaracterising ExOPlanet Satellite (CHEOPS) \citep{benz_cheops_2021} is an ESA S-class, proposal-based mission that observes one target at a time. Carrying a camera of 33.5\,cm, it was launched in 2019 and covers a broad optical bandpass of 330--1100\,nm. It has stayed in the 700\,km sun-synchronous LEO for 7 years and in its extended mission phase as of 2026. Unlike other missions, CHEOPS' main scientific goal is to measure precise radii of known exoplanets, from Super-Earth to sub-Neptune and detect secondary eclipses and phase curves for hot Jupiters, which leans more on parameter constraining side other than planet discovery. It achieves a photometric noise floor of ${\sim}20$\,ppm for the brightest targets, rising to ${\sim}60$\,ppm at $V = 11$ \citep{benz_cheops_2021}. It has a proven record of 14 eclipse detections, and will be a good candidate for Ariel's pre-mission confirmation. Specifically for Ariel, the CHEOPS AO-3 Guest Observers programme ``Ephemeris Refinement of Key Targets for the ESA-Ariel Mission'' was successfully proposed, proving that CHEOPS is already a top mission for Ariel's pre-mission confirmation. As mentioned in Section~\ref{sec:ecc_comparison}, parametric constraints from space mission can be as beneficial as direct eclipse detection for our purpose, as they can significantly shrink both eccentricity uncertainty and timing windows. The other advantage of CHEOPS is its stellar magnitude range, which can cover up to $V < 12$, a perfect complement for Pandora's (Section~\ref{sec:pandora}) NIR coverage.

Unlike TESS, CHEOPS is a single-target, proposal-based facility, so we cannot use the actual number of integration time to evaluate the stacked SNR for detectability calculation. Instead, we calculate the eclipse depth and single-event SNR based on its available response curve \citet{maxted_pycheops_2022} and noise model \citet{cabrera_plato_2021}. Then, we set up the threshold for stacked detectability as $N_{\rm obs} \leq 20$ eclipses for a 5-sigma detection, which is a reasonable number for eclipses.

\subsubsection{Pandora}
\label{sec:pandora}

The Pandora SmallSat \citep{barclay_pandora_2025} is a NASA mission designed to study exoplanet atmospheres using simultaneous visible (0.38--0.75~$\mu$m) and near-infrared (0.8--1.6~$\mu$m) spectroscopy with a 0.44\,m telescope. Its near-infrared detector array (NIRDA) channel is particularly well-suited for eclipse detection, as it matches with Ariel's working bandpass almost perfectly. We adopt the NIRDA response curve (throughput $\times$ quantum efficiency) from \texttt{pandorasat} v0.12.6 \citep{quintana_pandora_2024}, covering 0.8--1.6~$\mu$m with a mean response of 0.58 and effective wavelength of 1.30~$\mu$m.

Unlike TESS, CHEOPS, and PLATO, for which either empirical noise performance data or well-validated performance curves exist, or existing CCD documentation is available to the public, Pandora has not yet published the response curve and requires a numerical noise model. We therefore compute the single-eclipse detection SNR from first principles following the apparatus statistics in \citet{barclay_pandora_2025}.

The stellar signal rate (photoelectrons per second) is derived from the host star's $J$-band magnitude $m_J$:

\begin{equation}
\dot{S} = \frac{F_{\rm zp} \times 10^{-0.4 m_J} \times \Delta\lambda \times A_{\rm eff}}{E_{\rm photon}}
\label{eq:pandora_signal_rate}
\end{equation}

\noindent where $F_{\rm zp} = 3.13 \times 10^{-10}$~erg\,s$^{-1}$\,cm$^{-2}$\,\AA$^{-1}$ is the $J$-band zero-point flux, $\Delta\lambda = 8000$~\AA\ is the NIRDA bandwidth, $A_{\rm eff} = 1188$~cm$^2$ is the effective collecting area, and $E_{\rm photon} = hc / \lambda_{\rm mid}$ is the photon energy at the bandpass midpoint ($\lambda_{\rm mid} = 1.30$~$\mu$m). The total signal collected during an eclipse of duration $t_{\rm ecl}$ is:

\begin{equation}
S = \dot{S} \times t_{\rm ecl} \times f_{\rm duty}
\label{eq:pandora_signal}
\end{equation}

\noindent where $f_{\rm duty} = 0.60$ is approximated for Pandora's low-Earth orbit.

%\paragraph{Noise Budget}

The noise variance for a single eclipse observation includes four components:

\begin{equation}
\sigma^2 = \underbrace{S\vphantom{n_{\rm pix}}}_{\text{shot}} \;+\; \underbrace{n_{\rm pix} \, (r_{\rm bg} + r_{\rm dark}) \, t_{\rm eff}}_{\text{background + dark}} \;+\; \underbrace{n_{\rm pix} \, n_{\rm grp} \, \sigma_{\rm RN}^2}_{\text{read}}
\label{eq:pandora_noise}
\end{equation}

\noindent The adopted detector parameters from \citet{barclay_pandora_2025} are summarized as follows. The photometric aperture spans $n_{\rm pix} = 3 \times 400 = 1200$ pixels for white light integration. The background rate $r_{\rm bg} = 16$~e$^-$\,s$^{-1}$\,pix$^{-1}$ combines thermal emission (10), zodiacal light (4), and stray light (2). The dark current is $r_{\rm dark} = 1$~e$^-$\,s$^{-1}$\,pix$^{-1}$. The effective read noise is $\sigma_{\rm RN} = 9$~e$^-$ using Fowler-4 sampling, with $n_{\rm grp} = t_{\rm eff} / 8$~s readout groups in up-the-ramp (UTR) mode \citep{barclay_pandora_2025}.

Subsequently, the single-eclipse detection SNR is:

\begin{equation}
{\rm SNR}_{\rm single} = \frac{\delta \times 10^{-6} \times S}{\sigma \times \sqrt{1 + 1/\gamma}}
\label{eq:pandora_snr}
\end{equation}

\noindent where $\delta$ is the eclipse depth (ppm) from Section~\ref{sec:depth_framework} and the denominator includes a baseline correction factor with $\gamma = 7$, which accounts for the additional noise introduced by fitting the out-of-eclipse baseline. This correction represents a modest $\sim$7\% penalty on the SNR. Our noise budget contains no instrumental or astrophysical systematic floor, so it is optimistic for the brightest hosts (Fig.~\ref{fig:noise_comparison}). Adding a floor in quadrature, as for CHEOPS and PLATO, reduces the number of Pandora-feasible high-priority targets (Section~\ref{sec:synthesis}) from 154 to 153, 152 and 152 for floors of 10, 20 and 30\,ppm\,hr$^{1/2}$, respectively, as the noise for most of these targets is photon-limited; even a floor of 30\,ppm applied per eclipse without averaging leaves 143.

The number of eclipse observations required for a 5$\sigma$ detection then follows from Equation~\ref{eq:n_obs}. We define $N_{\rm obs} \leq 20$ as priority targets to fit for Pandora's potential pre-mission follow-up.

\subsubsection{PLATO}
\label{sec:plato}

PLATO \citep{rauer_plato_2014} is an ESA M3 mission planned for launch in March 2027 on an Ariane~6 rocket. It has 24 normal cameras and 2 fast cameras, giving ${\sim}1$\,m$^2$ equivalent collecting area. The bandpass of 500--1000\,nm is similar to TESS, but it has a 25\,s cadence which will capture eclipse ingress/egress well. It sits in the L2 orbit, which gives it a 93\% duty cycle. The 24 normal cameras are arranged in four groups of six, each group offset from the boresight so that any given target within the LOPS2 field is imaged by 6, 12, 18, or 24 cameras depending on its angular distance from the field centre; we take this per-target camera count, together with the noise, from the PLATO Input Catalogue (see below).

Its baseline observation strategies combines Long-duration Observation Phase (LOP) and Step-and-Stare operation phase. LOP consists of a long continuous observation of the southern field (LOPS2), lasting at least 2 years. The step-and-stare phase lasts 1-2 year in total, within which each sector will receive 2-5 months of observation time depending on the time spent in LOPs.

To calculate the stacked SNR for each covered target, we first cross-match the RA and DEC of the 808 targets with the PLATO Input Catalogue (tPIC2.2; \citealt{2026arXiv260403369M}) within 20\,arcsec. A target counts as covered if tPIC2.2 assigns it at least one observing camera. We adopt its beginning-of-life noise-to-signal ratio in ppm in one hour (\texttt{BOLrandomSysNSRNCAM\_T}), computed by the PLATO Performance Team following \citet{borner_plato_2024} and \citet{2026arXiv260404818C}, which accounts for the number of cameras observing the target and for photometric contamination. We then calculate the number of eclipses achievable by
\begin{equation}
N_{\rm ecl} = \frac{T_{\rm LOP}}{P} \times f_{\rm duty}
\label{eq:n_ecl_plato}
\end{equation}
where $T_{\rm LOP} = 2$ years is the duration of the long stare, $P$ is the orbital period of the target, and $f_{\rm duty} = 0.93$ is the duty cycle. We then calculate the single-eclipse depth with the response curve from \citet{jannsen_platosim_2024}. The tPIC2.2 noise is scaled from one hour to the eclipse duration of each target.

%%%%%%%%%%%%%%%%%%%%%%%%%%%%%%%%%%%%%%%%%%%%%%%%%%%%%%%%%%%%%%%%%%
% SECTION 4: RESULTS
%%%%%%%%%%%%%%%%%%%%%%%%%%%%%%%%%%%%%%%%%%%%%%%%%%%%%%%%%%%%%%%%%%
\section{Results}
\label{sec:results}

\subsection{Eccentricity Model Comparison}
\label{sec:ecc_comparison}

To validate our eccentricity prior models, we compare the Beta (K13) and Rayleigh-Exponential (RE) posterior estimates against the catalogued RV eccentricities for the 808 planets in our sample. We note that this is a consistency check rather than an independent validation, since the RE hyperparameters are calibrated on the same catalogue. The RE model demonstrates substantially superior agreement with RV data across multiple metrics (Figure~\ref{fig:ecc_model_comparison}).

The RE model reduces the mean absolute deviation from RV values to 0.046, compared to 0.111 for the Beta model---a 58\% improvement in accuracy. This enhanced performance is further evidenced by a much stronger correlation with RV measurements (Pearson $r = 0.958$ for RE vs.~$r = 0.627$ for Beta). At the individual planet level, the RE model produces eccentricity estimates closer to RV values for 502 of 808 targets (62.1\%). The RE model also exhibits substantially reduced scatter (standard deviation of residuals: 0.032 vs.~0.089 for Beta) and lower systematic bias (+0.046 vs.~+0.105 for Beta).

This improved eccentricity precision directly impacts ambiguous target identification. The RE model's tighter posteriors reduce the ambiguous candidate count from 121 (Beta) to 104 (RE), reflecting more confident geometric classifications. We adopt the RE model for all subsequent analyses given its stronger empirical validation and physically motivated period--mass dependence.

\subsection{Geometric Uncertainty Population}
\label{sec:geometric_population}

\subsubsection{Population-level Eclipse Probabilities}

We classify each target into one of three eclipse regimes based on the posterior distributions of $b_{\rm occ}$ derived from our MCMC sampling (Section~\ref{sec:regime}). As expected for a sample of transiting planets with predominantly low eccentricities, the vast majority exhibit high eclipse probabilities. Ranked by dominant regime (the regime with highest posterior probability), 772 targets (95.54\%) are true eclipses, with 25 (3.09\%) categorized as grazing eclipses and 11 (1.36\%) as false eclipses (no occultation).

Under our ambiguity definition (Equation~\ref{eq:ambiguous}), 104 targets (12.87\%) exhibit uncertain eclipse occurrence requiring observational confirmation. Conversely, 691 systems (85.52\%) are high-confidence eclipsers ($P_{\rm true} \geq 0.9$), and only 7 targets (0.87\%) are confident non-eclipsers ($P_{\rm false} \geq 0.9$).

\subsubsection{Ambiguous Candidates Identification}
\label{sec:ambiguity_threshold_sensitivity}

The 104 geometrically ambiguous targets identified in our analysis represent a significant subset requiring pre-mission confirmation. These systems exhibit moderate eccentricities ($e \sim 0.05$--$0.15$) with impact parameters near the stellar limb ($b_{\rm occ} \sim 1$), creating substantial uncertainty in eclipse occurrence. Figure~\ref{fig:ambiguity_sensitivity} demonstrates the robustness of our target selection, showing that the ambiguous candidate count remains relatively stable across reasonable threshold choices. Our adopted 10\%/90\% thresholds (Equation~\ref{eq:ambiguous}) balance mission risk tolerance with observational feasibility.

Among these 104 ambiguous targets, 64 (61.54\%) have high observational priority with $N_{\rm int} \leq 10$ Ariel eclipse observations, indicating relatively bright targets with deep eclipse signals that would be efficiently confirmed through pre-mission follow-up. These high-priority candidates span Tier~1 (11 targets), Tier~2 (41 targets), and Tier~3 (12 targets), demonstrating that geometric ambiguity affects targets across all mission tiers.

\subsection{Timing Uncertainty Population}
\label{sec:timing_population}

\subsubsection{Population-level Timing Uncertainties}

\begin{figure*}
\centering
\includegraphics[width=\textwidth]{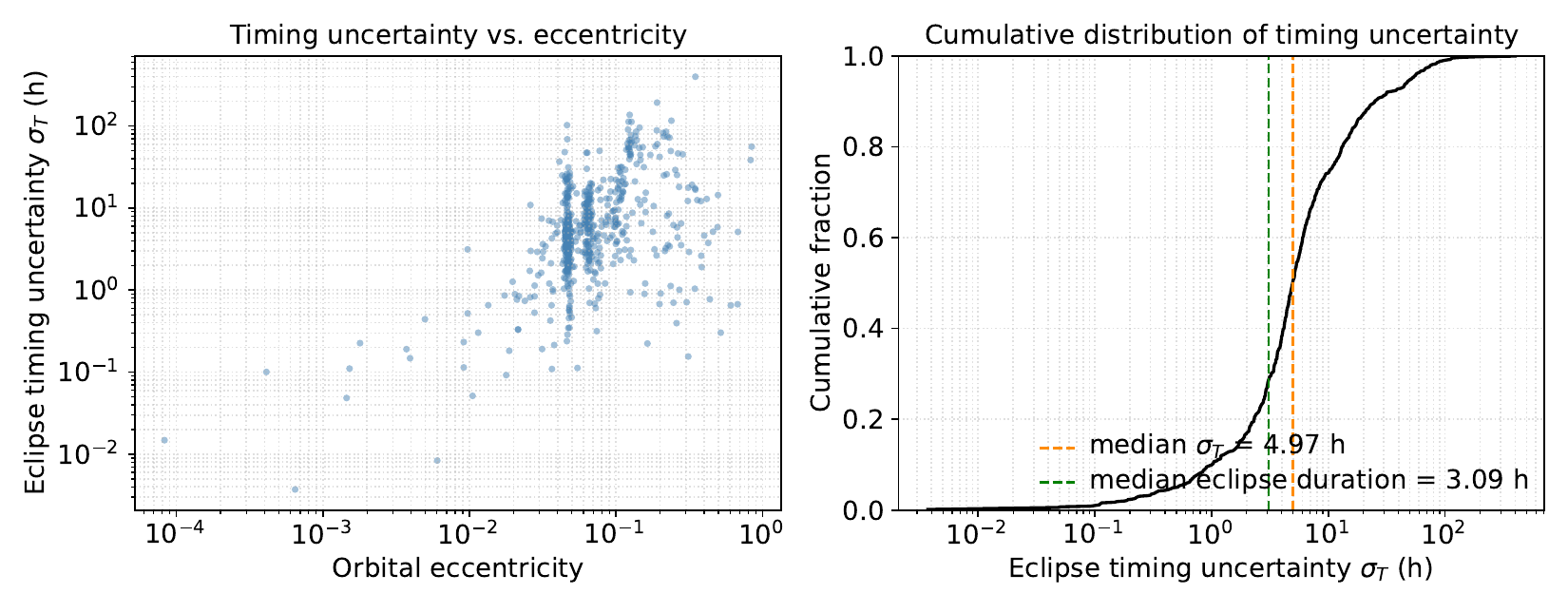}
\caption{Propagation of orbital parameter uncertainties to eclipse timing for the 691 high-confidence eclipsers ($P_{\rm true} > 0.9$). \textbf{Panel A:} Combined eclipse timing uncertainty ($\sigma_T$, upper plus lower error bars, in hours) versus posterior orbital eccentricity. Timing uncertainty scales with eccentricity through the non-linear dependence of the mid-eclipse offset on $e\cos\omega$, spanning from a few minutes for near-circular orbits to several hundred hours for eccentric, poorly constrained systems. The vertical concentrations (most prominently at $e \approx 0.05$) are targets with a catalogued circular orbit and no eccentricity uncertainty, whose posterior equals the RE prior of their mass--period bin (Section~\ref{sec:rv_circular}). \textbf{Panel B:} Cumulative distribution function (CDF) of $\sigma_T$. The median timing uncertainty is 4.97\,h, exceeding the median eclipse duration of 3.09\,h (green dashed line); 510 of the 691 high-confidence eclipsers (73.8\%) have $\sigma_T$ larger than their own eclipse duration and are therefore flagged as timing-ambiguous.}
\label{fig:observable_uncertainties}
\end{figure*}

For high-confidence eclipsers ($P_{\rm true} > 0.9$), we propagate orbital parameter uncertainties through to eclipse mid-time predictions following Section~\ref{sec:timing}. Eclipse timing uncertainties span four orders of magnitude across our sample, from sub-hour precision for well-characterised circular orbits to $>400$ hours for systems with significant eccentricity and poorly constrained argument of periastron. The median combined timing uncertainty (upper plus lower error bars) is 4.97 hours, while the median eclipse duration is 3.09 hours. Figure~\ref{fig:observable_uncertainties} shows that timing uncertainty scales strongly with eccentricity due to the non-linear dependence of eclipse phase on $e \cos \omega$ (Equation~\ref{eq:delta_t}).

Among the 691 high-confidence eclipsers, 510 targets (73.81\%) have combined timing uncertainties that exceed their eclipse durations, meeting our criterion for timing-ambiguous targets (Equation~\ref{eq:timing_ambiguous}). These systems require pre-mission timing refinement to enable efficient Ariel scheduling. Notably, 283 targets (40.96\%) exhibit very high uncertainty, with combined error bars exceeding twice the eclipse duration. The cumulative distribution (Figure~\ref{fig:observable_uncertainties}, Panel B) reveals the wide range of timing precision across the sample, with extreme cases requiring hundreds of hours of scheduling margin.

\subsubsection{High-Uncertainty Candidates Identification}

The timing-ambiguous population exhibits distinct characteristics compared to geometrically ambiguous targets. While geometric ambiguity arises from moderate eccentricity near critical impact parameter values, timing ambiguity stems from either (1) high eccentricity with uncertain $\omega$, or (2) insufficient observational baseline for precise period determination. These 510 targets span the full range of planetary masses and periods in our sample, indicating that timing uncertainty is not strongly confined to specific orbital regimes.

Among the 510 timing-ambiguous targets, 258 (50.59\%) have high observational priority with $N_{\rm int} \leq 10$ Ariel eclipse observations. These high-priority candidates are distributed across Tier~1 (38 targets), Tier~2 (168 targets), and Tier~3 (52 targets). The substantial fraction of bright, high-SNR targets with timing uncertainties exceeding eclipse duration underscores the importance of pre-mission timing refinement even for systems with confirmed eclipse occurrence.

For Ariel mission planning, timing-ambiguous targets pose scheduling challenges distinct from geometric ambiguity. Even with confirmed eclipse occurrence, large timing windows force conservative observation scheduling with increased overhead. Pre-mission eclipse observations can substantially reduce these uncertainties, with the improvement depending on the timing precision and the time baseline of the new data. Section~\ref{sec:instrument_results} evaluates which timing-ambiguous targets are feasible for multi-instrument follow-up observations.

%%%%%%%%%%%%%%%%%%%%%%%%%%%%%%%%%%%%%%%%%%%%%%%%%%%%%%%%%%%%%%%%%%
% SECTION 4 (continued): MULTI-INSTRUMENT RESULTS
%%%%%%%%%%%%%%%%%%%%%%%%%%%%%%%%%%%%%%%%%%%%%%%%%%%%%%%%%%%%%%%%%%

\subsection{Multi-Instrument Confirmation Results}
\label{sec:instrument_results}
As discussed in Section~\ref{sec:multiinstrument}, we apply our eclipse depth and detectability framework to evaluate the feasibility of confirming ambiguous targets with TESS, CHEOPS, Pandora, and PLATO. We report the results separately for geometric and timing-ambiguous populations, highlighting the most promising candidates for pre-mission follow-up.

\subsubsection{TESS}

Upon all of our high-priority Ariel ambiguous eclipsers, only 4 targets have a predicted stacked $\mathrm{SNR} > 5$. KELT-14b is the geometric ambiguous one with $P_{\rm true} = 0.75$ and a stacked $\mathrm{SNR} = 8.2$. KELT-23Ab, KELT-17b and TOI-1516b are the timing ambiguous ones with $P_{\rm true} > 0.99$, with stacked SNR of 6.5, 6.5 and 5.1 respectively. We then collected their actual lightcurves and stacked all available observations, and found that KELT-14b is the only one with a measured $\mathrm{SNR} > 5$ at 5.3, while KELT-17b has a measured SNR of 4.1, which makes it detectable at $3\sigma$ but not $5\sigma$. KELT-23Ab and TOI-1516b did not yield detectable eclipse signals in the stacked data. The ${\sim}35\%$ systematic underestimation of SNR between the stacked measurement and the prediction is due to the phase curve dilution when fitting a single eclipse, rather than a full phase curve model in the published data (see Appendix~\ref{app:depth_validation}). The out-of-eclipse baseline sampled dayside emission where the dayside emission is already reduced. We still regard the existence of KELT-14b and KELT-17b eclipses as confirmed, although further confirmation from other facilities or future scan would increase the confidence level.

\subsubsection{CHEOPS}

Among all the high-priority ambiguous targets, 20 are feasible for CHEOPS to confirm, 8 of which are geometrically ambiguous and 12 timing-ambiguous. Note that these exclude targets with already confirmed eclipses, leaving them open for future proposal opportunities.

\subsubsection{Pandora}

Of the 256 high-priority ambiguous targets, 154 (60\%) are feasible for Pandora eclipse confirmation using the $T_{\rm day}$ model, comprising 37 geometrically ambiguous and 117 timing-ambiguous targets. This makes Pandora the single most productive instrument in our analysis, exceeding the combined reach of TESS, CHEOPS, and PLATO. Of these, 40 require only a single eclipse observation ($N_{\rm obs} = 1$) and 91 require five or fewer, which is well-aligned with Pandora's one-year mission lifetime.

\subsubsection{PLATO}

We derived 10 confirmable high-priority ambiguous eclipsers which can achieve a stacked SNR $>5$ within the FOV in LOPS2, while there is a total of 59 Ariel targets covered inside. The per-target camera count (6, 12, 18, or 24) comes from tPIC2.2; most targets receive only 6--12 cameras, which reduces their effective collecting area and stacked SNR accordingly.

Note that this analysis only considered the officially released LOPS2 proposed in \citet{nascimbeni_plato_2025}. We also did not consider the Step-and-Stare all sky survey, since we don't know the exact footprint and each field only receives up to 5 months of the observation time, the stacked SNR drops by ${\sim}30$--$40\%$.

\subsection{Cross-Instrument Synthesis}
\label{sec:synthesis}

Of the 256 high-priority unconfirmed ambiguous targets (N$_{\rm int} \leq 10$ and either geometrically or timing ambiguous, excluding 66 targets with previously published eclipse detections), 154 (60\%) are confirmable by at least one of the four instruments, while 28 are confirmable by two or more instruments. KELT-14b (Tier 3) is the only target confirmable by all four instruments: TESS archival data yields a measured SNR of 5.3, PLATO predicts a 2-year stacked SNR of 87.8, CHEOPS requires 5 observations for 5$\sigma$ detection, and Pandora requires only 1 observation.

\input{tables/Cross_Instrument_Summary.tex}

\input{tables/Top_Candidates.tex}

\begin{figure*}
\centering
\includegraphics[width=\textwidth]{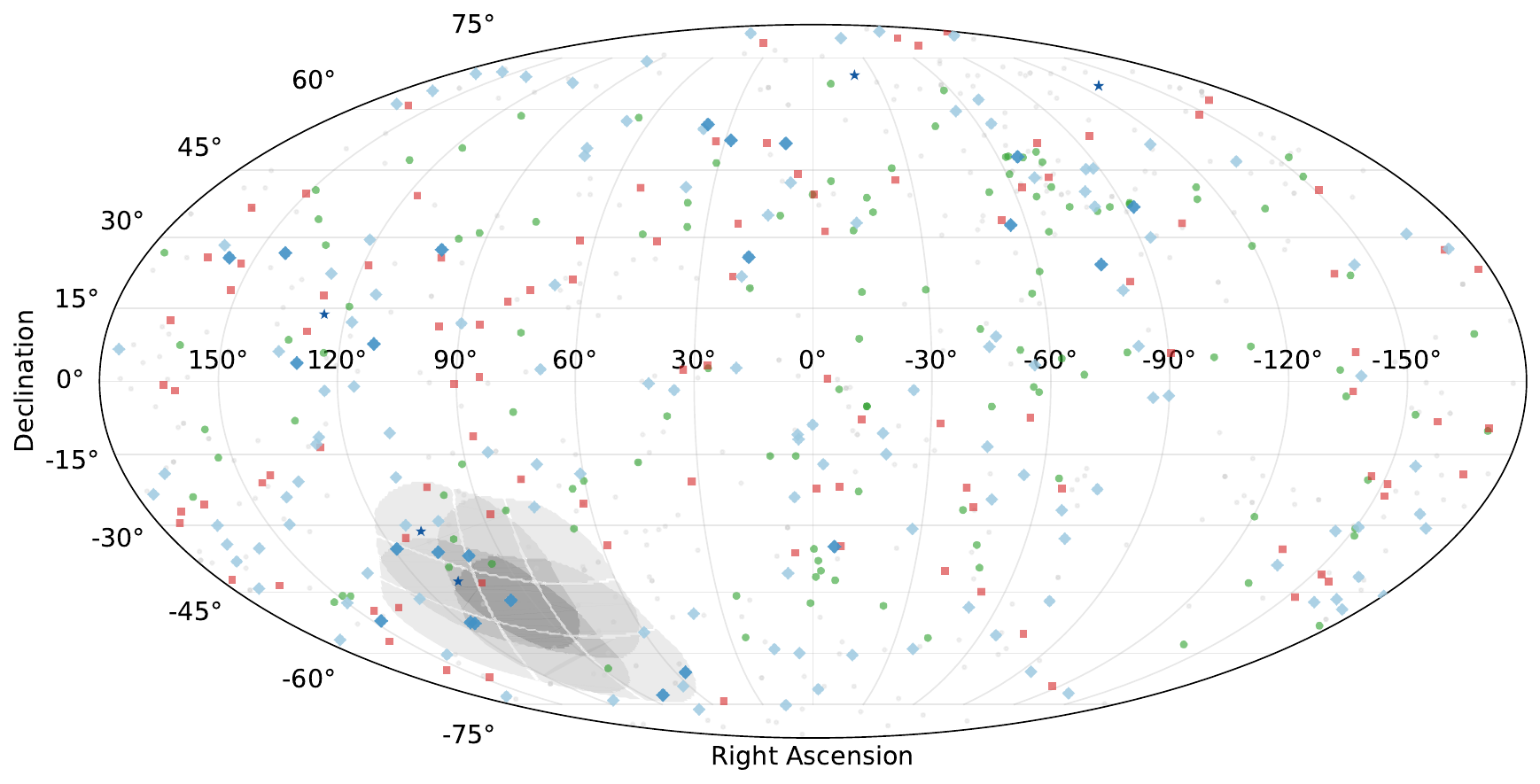}
\caption{Sky distribution of the 808 Ariel MCS targets in equatorial coordinates (Mollweide projection, astronomical convention with RA increasing leftward), color-coded by eclipse confirmation status. Light-grey points ($N = 431$) are non-ambiguous or low-priority targets; green points ($N = 121$) mark targets with eclipses already observed; red squares ($N = 102$) mark unconfirmable high-priority ambiguous targets for which no instrument in our analysis can reach a $5\sigma$ detection. Blue diamonds and stars in increasing saturation indicate ambiguous targets confirmable by 1, 2, or 3+ instruments ($N = 126$, $23$, $5$; single-hue ramp). The shaded grey footprint marks the PLATO LOPS2 field of view, with darker shades indicating zones covered by more cameras (6/12/18/24).}
\label{fig:sky_map}
\end{figure*}

\begin{figure*}
\centering
\includegraphics[width=\textwidth]{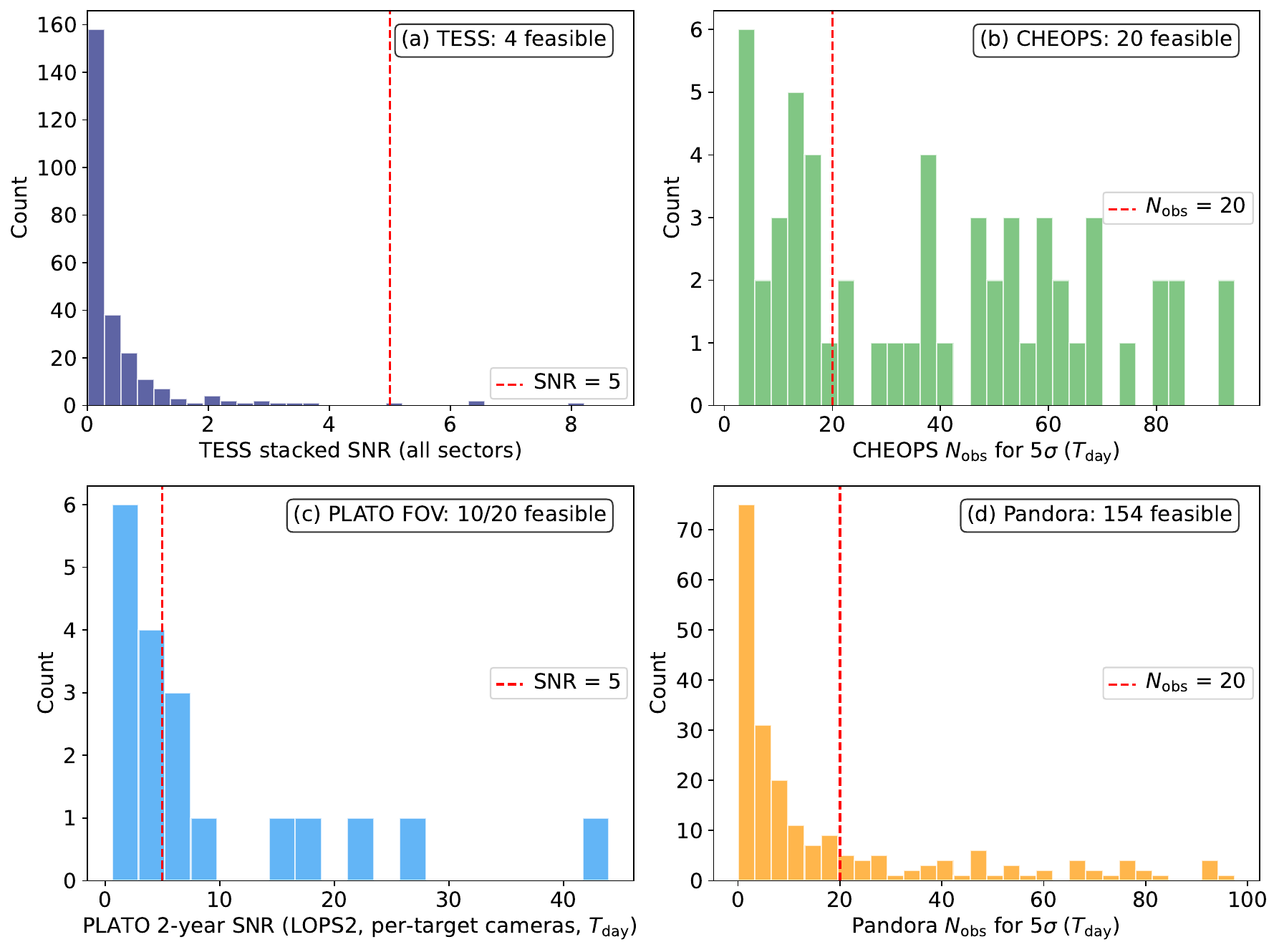}
\caption{Eclipse detectability distributions for the 256 high-priority unconfirmed ambiguous targets (N$_{\rm int} \leq 10$) across four instruments, using the T$_{\rm day}$ (dayside-redistribution) temperature model. \textbf{(a)} TESS total SNR across all observed sectors. \textbf{(b)} CHEOPS number of eclipses required for 5$\sigma$ detection. \textbf{(c)} PLATO 2-year stare SNR using the per-target noise from tPIC2.2, restricted to targets in the LOPS2 field of view. \textbf{(d)} Pandora number of eclipses required for 5$\sigma$ detection. Red dashed lines indicate feasibility thresholds (SNR $= 5$ for survey instruments; $N_{\rm obs} = 20$ for single-target instruments).}
\label{fig:feasibility_summary}
\end{figure*}

%%%%%%%%%%%%%%%%%%%%%%%%%%%%%%%%%%%%%%%%%%%%%%%%%%%%%%%%%%%%%%%%%%
% SECTION 5: DISCUSSION
%%%%%%%%%%%%%%%%%%%%%%%%%%%%%%%%%%%%%%%%%%%%%%%%%%%%%%%%%%%%%%%%%%
\section{Discussion}
\label{sec:discussion}

\subsection{Confirmation Strategy and Timeline}
\label{sec:timeline}
For Ariel's pre-mission eclipse confirmation, the timeline for different instruments should be treated differently. As for TESS in its extended mission, we have checked the archival data for the ambiguous targets and found KELT14b already stackable. If future follow-ups from the ground or other missions are available, that can be used to further solidify the finding. For future data, we should monitor the incoming scans once they are released, especially for the 154 high-priority confirmable targets.

For CHEOPS, just as discussed in Section~\ref{sec:cheops}, it is proposal-based and has only just finished announcing the AO-6 results. Given AO-6 covers Oct 1, 2025 to Sep 30, 2026, it is approaching the last year of the first mission extension (EM1). If the EM2 is approved, these targets' confirmation can be proposed. But based on the design intent of CHEOPS that the synergy between CHEOPS and Ariel is ephemeris maintenance and parameter refinement, it could even go beyond the 20 unconfirmed targets that are detectable by CHEOPS, as any refinement in relevant parameters would be helpful to narrow the uncertainty both geometrically and timely. While there is no official announcement for the AO-7 call, it would be open for proposals in late 2026 based on the previous AO timeline, and that gives us 3 years to prepare for the confirmation for the high-priority targets.

As for Pandora, it has the most potential and is already in-orbit, launched on Jan 11, 2026. As discussed in Section~\ref{sec:pandora}, it can theoretically confirm 154 of the high-priority targets. Pandora's prime mission runs 2026--2027, with a potential extended mission thereafter. In Section~\ref{sec:pandora_comparison}, we discussed the overlap between the current proposed list of Pandora targets and ours. There is no current information on whether the team will accept proposals during a potential extended mission, but if they do, proposing should be started by late 2026 and the follow-up would be expected to complete around 2027--2028, which is still well before Ariel's launch in 2031.

For PLATO, which is planned for launch in March 2027, the science team has announced the first long stare field. With its rotation of 90 degrees every 3 months to keep the solar panel illuminated, it will deliver naturally quarterly data segments. The first statistical-sample data release (lightcurves + basic products) is expected around 9 months after the end of Q1, and from Q2 onward each quarterly statistical release follows 6 months after the end of the corresponding quarter \citep{rauer_plato_2025}. For the prime sample (high-value asteroseismic + planet characterisation), Q1 data will be released 1.5 years after the end of Q1, with subsequent quarters released 1.25 years after each quarter. The first statistical-sample release is therefore expected in early 2028 and the first prime-sample release in early 2029. Since PLATO will survey LOPS2 for 2 years first, completion is expected by mid-2029, so the LOPS2 data covering these 10 targets (Table~\ref{tab:cross_instrument_summary}) will be available roughly 1.5 years before Ariel's 2031 launch. Depending on the step-and-stare footprint, we may be able to confirm additional targets outside LOPS2.

\subsection{The Unconfirmable Population}
\label{sec:unconfirmable}

Of the 256 high-priority unconfirmed ambiguous targets ($N_{\rm int} \leq 10$), 154 are confirmable by at least one instrument (Section~\ref{sec:instrument_results}), leaving 102 unconfirmable targets (39.8\%). Figure~\ref{fig:unconfirmable_pop} compares these two populations in equilibrium temperature-planet radius space.

The unconfirmable targets are generally cooler and smaller, reflecting weaker thermal emission at lower dayside temperatures combined with smaller planet-to-star area ratios, yielding eclipse depths too shallow for detection by TESS, CHEOPS, PLATO, or Pandora.

These targets represent an irreducible scheduling risk for Ariel under current observational capabilities. Possible mitigation strategies include ground-based radial velocity monitoring with high-precision spectrographs (e.g., ESPRESSO, CARMENES) to refine orbital eccentricities and reduce timing uncertainties without requiring direct eclipse detection.

\subsection{Comparison with Pandora's Official Target Selection}
\label{sec:pandora_comparison}

Our eclipse confirmation analysis identifies 338 Ariel targets as detectable by Pandora's NIRDA channel based on eclipse signal-to-noise ratio under the $T_{\rm day}$ fiducial model (Section~\ref{sec:pandora}). To contextualize these results, we cross-matched our target list with Pandora's official 376-target list ranked by the Stellar Density Metric \citep[SDM;][]{barclay_pandora_2025}. The SDM incorporates the Transmission Spectroscopy Metric \citep[TSM;][]{kempton_framework_2018}, which indicates how strong of a spectral signal a planet's atmosphere would provide relative to that of other planets, and stellar rotational variability. The Pandora team limits targets to those with orbital periods $< 18$ days around stars with effective temperatures $< 5300$\,K, with host star magnitudes restricted to $7.0 < J < 11.5$ and $H < 11.0$ to prevent detector saturation. Targets passing these restrictions are then ranked by SDM, with the top 20 designated as the primary target list and ranks 21--40 as the secondary target list.

The cross-match reveals minimal overlap: only 18 of our 338 Pandora-detectable targets (5.3\%) appear in Pandora's official list (Table~\ref{tab:pandora_crossmatch}). Conversely, only 18 of Pandora's 376 official targets (4.8\%) are detectable for eclipse confirmation in our analysis. Among the 18 overlapping targets (Table~\ref{tab:pandora_overlap_targets}), three rank within Pandora's top 20 primary targets (WASP-69\,b, rank 2; WASP-177\,b, rank 6; WASP-52\,b, rank 8), with the remaining 15 distributed across lower-priority tiers. Notably, WASP-43\,b---which exhibits the highest eclipse SNR (9.42) among overlaps and requires only a single observation for 5$\sigma$ detection---ranks 83rd in Pandora's list, likely reflecting its extensive prior characterization that reduces its value for new atmospheric observations.

This divergence reveals the fundamental distinction between the scientific goals of Ariel and Pandora: Ariel prioritizes atmospheric characterization of a broad exoplanet population requiring both transits and eclipses, while Pandora's primary mission focuses on stellar variability characterization through simultaneous visible and near-infrared transit observations. Pandora's target selection optimizes for transmission spectroscopy: cool planets with large atmospheric scale heights produce deeper transit signals in both VISDA and NIRDA channels, while cooler host stars minimize stellar contamination. In contrast, Ariel's Mission Candidate Sample is predominantly composed of hot Jupiters, which exhibit strong thermal emission ideal for eclipse spectroscopy but are suboptimal for transmission studies due to small scale heights and hot host stars. This fundamental difference in science drivers explains the minimal 5.3\% overlap between our eclipse-detectable targets and Pandora's official list.

\input{tables/Pandora_Crossmatch.tex}

\input{tables/Pandora_Overlap_Targets.tex}

%%%%%%%%%%%%%%%%%%%%%%%%%%%%%%%%%%%%%%%%%%%%%%%%%%%%%%%%%%%%%%%%%%
% SECTION 6: CONCLUSIONS
%%%%%%%%%%%%%%%%%%%%%%%%%%%%%%%%%%%%%%%%%%%%%%%%%%%%%%%%%%%%%%%%%%
\section{Conclusions}
\label{sec:conclusions}

We developed a method to systematically quantify the uncertainties on the predicted occurrence and timing of eclipses for the 808 planets in the Ariel Mission Candidate Sample, and assessed the feasibility of their confirmation from space-borne telescopes prior to launch. Our main conclusions are:

\begin{enumerate}

\item \textbf{Eccentricity modelling matters.} By calibrating the RE prior in period--mass bins, we reduced the mean absolute deviation from RV eccentricities by 58\% (0.046 vs.\ 0.111) compared to the commonly adopted Beta prior from \citet{Kipping_2013}. The resulting posterior distributions strongly constrain eclipse geometry parameters. We recommend adopting physically motivated, mass- and period-dependent priors for population-level eclipse analyses.

\item \textbf{A meaningful minority of Ariel targets have uncertain eclipses.} Of the 808 MCs, 104 (12.9\%) are geometrically ambiguous within current orbital uncertainties, precluding confident predictions of eclipse occurrence. A further 510 (73.8\%) of high-confidence eclipsers have timing uncertainties exceeding their eclipse durations, posing scheduling risks for Ariel. Among these, 256 high-priority targets ($N_{\rm int} \leq 10$) require pre-mission confirmation.

\item \textbf{Most high-priority ambiguous targets are confirmable before Ariel's launch.} Of the 256 high-priority targets, 154 (60\%) are confirmable by at least one of the four instruments evaluated, and 28 by two or more. Pandora, CHEOPS, PLATO (within the LOPS2 field of view), and TESS archival data can address 154, 20, 10, and 4 targets respectively (with overlap; see Table~\ref{tab:cross_instrument_summary}). The 102 unconfirmable targets are predominantly cooler, smaller planets whose eclipse depths fall below current detection thresholds.

\item \textbf{A coordinated multi-instrument campaign is both feasible and timely.} TESS archival data can confirm a small number of bright targets immediately. CHEOPS proposals through AO-7 (expected late 2026) can address 20 bright targets, with additional value from ephemeris refinement. Pandora, launched in January 2026, can observe up to 154 targets if its science interest is expanded beyond the transit light source effect. PLATO's first LOPS2 data are expected from early 2028, covering 10 confirmable targets. With complementary wavelength coverage (0.5--1.6~$\mu$m) and observing strategies, these missions collectively address the full range of ambiguous targets before Ariel's 2031 launch.

\item \textbf{Catalogued circular orbits with RV data reduce confirmation urgency.} We identify 439 targets whose catalogued $e = 0$ reflects RV non-detection of eccentricity rather than a measured value. The RE population prior likely overestimates timing uncertainties for these systems, and they should be treated as lower-priority confirmation candidates.

\end{enumerate}

We present a prioritised target list and instrument-specific detectability metrics to guide pre-mission eclipse confirmation efforts. The master catalogue, including all derived eclipse probabilities, timing uncertainties, and detectability limits for the 808 MCs, is publicly available as supplementary material. In addition, we provide an open-source pipeline\footnote{\url{https://github.com/zoutongshen/ariel-eclipse-tool}} that accepts arbitrary instrument configurations (response curve, noise model, and observing strategy) and returns eclipse depths, SNR estimates, and target selection for any facility, enabling the community to extend this analysis to future or proposed instruments. We encourage the community to incorporate these results into follow-up proposal planning for CHEOPS, Pandora, and PLATO to maximise the scientific return of Ariel's emission spectroscopy programme.

\section*{Data Availability}
The Ariel Mission Candidate Sample is publicly available at \url{https://github.com/arielmission-space/Mission_Candidate_Sample}. The master catalogue of derived eclipse probabilities, timing uncertainties and detectability limits for the 808 targets is available as online supplementary material. The eclipse analysis pipeline is available at \url{https://github.com/zoutongshen/ariel-eclipse-tool}. Other data products are available from the corresponding author on reasonable request.

\section*{Conflict of Interest}
The authors declare no conflict of interest.

%%%%%%%%%%%%%%%%%%%% REFERENCES %%%%%%%%%%%%%%%%%%

\bibliographystyle{rasti}
\bibliography{main}
%%%%%%%%%%%%%%%%%%%% APPENDICES %%%%%%%%%%%%%%%%%%

\clearpage
\onecolumn
\appendix

\section{Supplementary Figures}
\label{app:supplementary_figures}

This appendix collects figures that support specific claims in the main text but are not essential to the narrative flow. Each figure is preceded by a short pointer to the section in which it is referenced.

\medskip
\noindent Figure~\ref{fig:ecc_model_comparison} expands the eccentricity-model comparison summarised in Section~\ref{sec:ecc_comparison}. For each of the 808 Ariel MCS targets we overplot the Beta (K13) and Rayleigh-Exponential (RE) posterior eccentricity estimates against the catalogued RV-derived values, making visible the residual structure that drives our preference for the RE model as the fiducial prior throughout the paper.

\par\medskip
\begin{center}
\includegraphics[width=\textwidth]{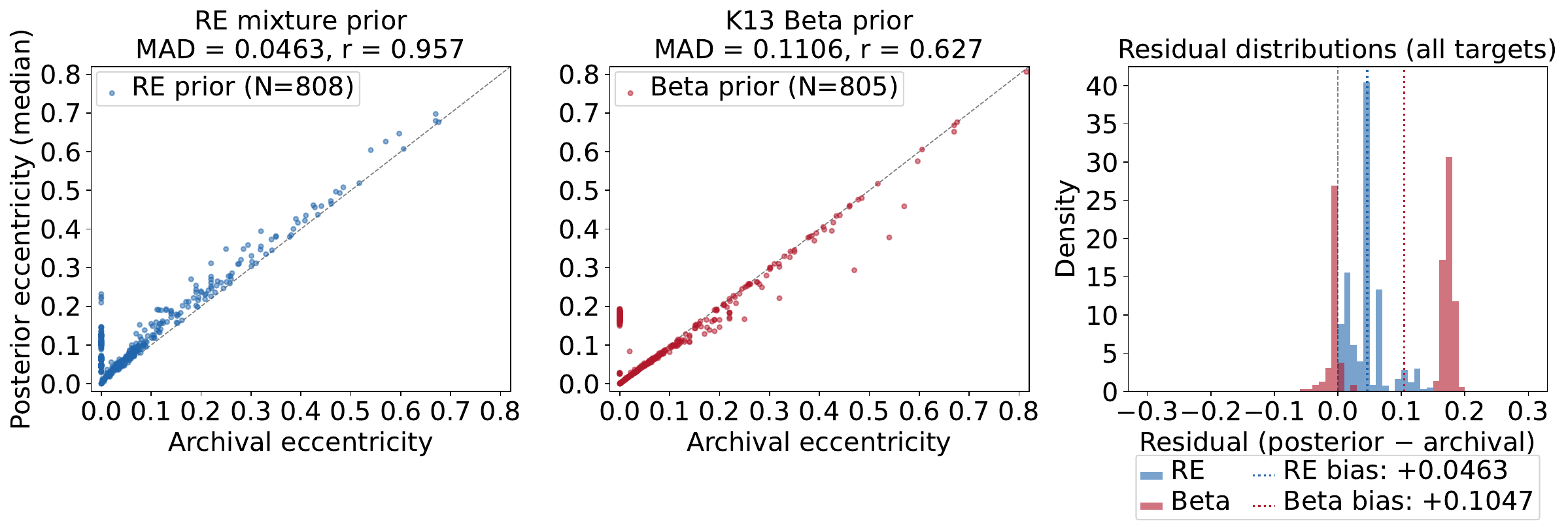}
\end{center}
\captionof{figure}{Comparison of Beta and RE eccentricity models against RV-derived input values across 808 planets, showing the RE model achieves substantially better agreement (mean absolute deviation 0.046 vs.~0.111) and stronger correlation (0.958 vs.~0.627) with the catalogued RV values.}
\label{fig:ecc_model_comparison}
\par\medskip

\medskip
\noindent The ambiguous-target selection in Section~\ref{sec:ambiguity_threshold_sensitivity} adopts a 10\%/90\% probability threshold (Equation~\ref{eq:ambiguous}); Figure~\ref{fig:ambiguity_sensitivity} sweeps this threshold to show that the ambiguous count is weakly sensitive to reasonable choices, supporting the robustness of the adopted boundary. Figure~\ref{fig:unconfirmable_pop} then places the 102 high-priority unconfirmable targets ($N_{\rm int} \leq 10$; Section~\ref{sec:unconfirmable}) in the equilibrium-temperature / planet-radius plane alongside their confirmable counterparts, illustrating that the unconfirmable population is concentrated at cooler temperatures and smaller radii where thermal emission is weakest.

\par\medskip
\noindent
\begin{minipage}[t]{0.48\textwidth}
\centering
\includegraphics[width=\linewidth]{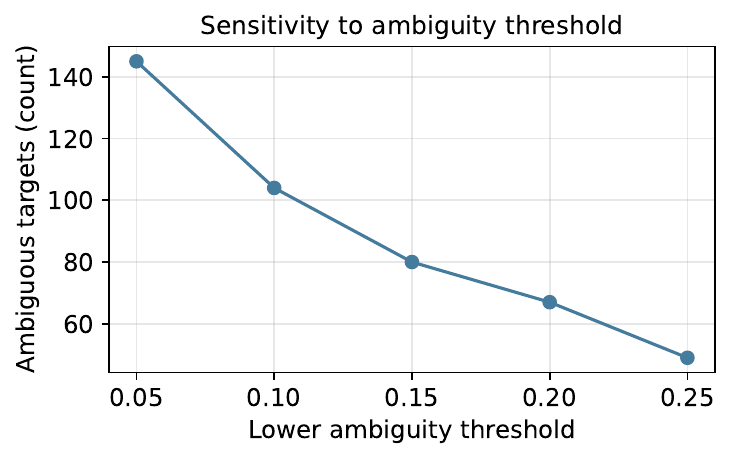}
\captionof{figure}{Sensitivity of the ambiguous target count to the choice of probability threshold. The x-axis shows the lower threshold in Equation~\ref{eq:ambiguous} with an upper threshold of $1-x$.}
\label{fig:ambiguity_sensitivity}
\end{minipage}\hfill
\begin{minipage}[t]{0.48\textwidth}
\centering
\includegraphics[width=\linewidth]{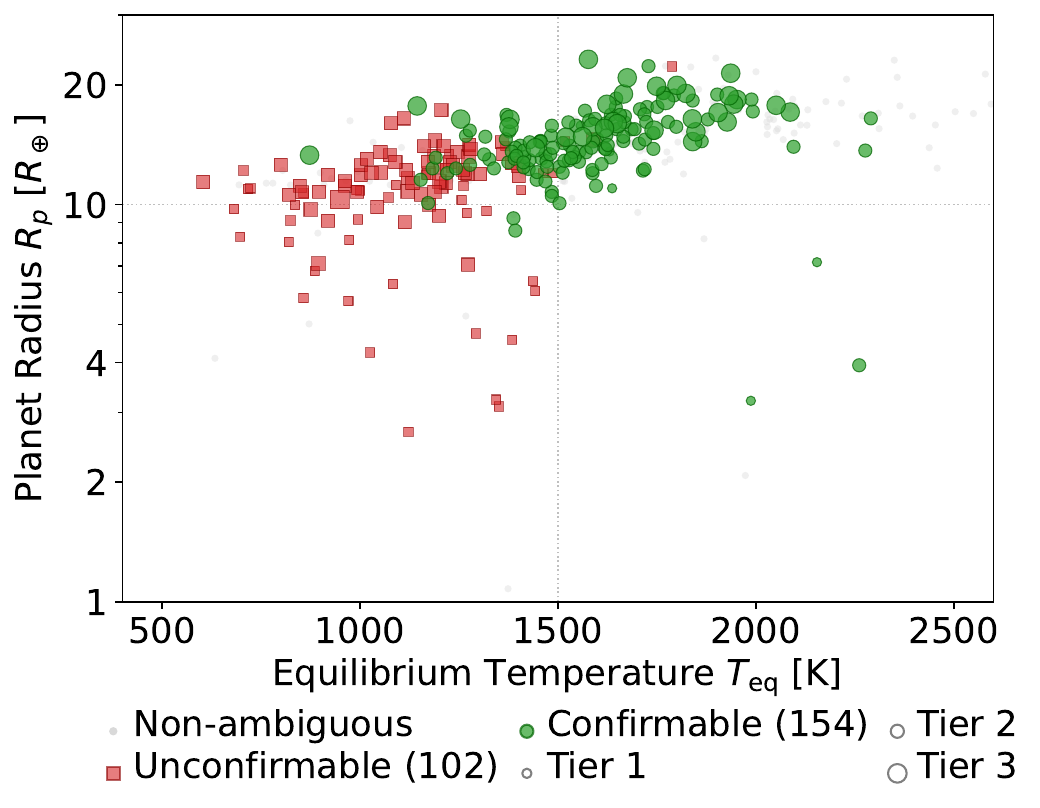}
\captionof{figure}{Equilibrium temperature versus planet radius for high-priority ambiguous targets ($N_{\rm int} \leq 10$) that remain unconfirmed. Green circles denote targets confirmable by at least one instrument; red squares denote unconfirmable targets for which no current facility can achieve a $5\sigma$ eclipse detection. Marker size scales with Ariel tier (largest = Tier~3). Grey points show non-ambiguous high-priority targets for reference. Dotted lines mark $T_{\rm eq} = 1500$\,K and $R_p = 10\,R_\oplus$. The unconfirmable population is concentrated at cooler temperatures and smaller radii, where thermal emission is weaker and eclipse depths fall below current detection thresholds.}
\label{fig:unconfirmable_pop}
\end{minipage}
\par\medskip

\clearpage
\section{RE Hyperparameters}
\label{app:re_hyperparameters}

Table~\ref{tab:re_bins} lists the fitted Rayleigh-Exponential hyperparameters referenced in Section~\ref{sec:re_prior}, where they define the population prior used for timing-uncertainty estimation. The 808-target Ariel MCS is partitioned into a physically-motivated $5\times4$ grid (five mass bins, four period bins); bins with fewer than four RV-eccentric systems inherit the global fallback values ($\alpha = 0.616$, $\lambda = 5.34$, $\sigma = 0.036$).

\par\medskip
\captionof{table}{Rayleigh-Exponential hyperparameters by mass and period bins. $N_{\rm targets}$: Number of Ariel MCS targets in bin. $N_{\rm pop}$: Number of planets with $e > 0$ used for fitting. Bins with $N_{\rm pop} < 4$ use global fallback hyperparameters.}
\label{tab:re_bins}
\input{tables/RE_Hyperparameters.tex}
\par\medskip

\clearpage
\section{Complete Feasible Target List}
\label{app:feasible_full}

Table~\ref{tab:feasible_full} lists all 154 high-priority ambiguous Ariel targets ($N_{\rm int} \leq 10$) that are confirmable by at least one of the four facilities considered in Section~\ref{sec:instrument_results}, using the $T_{\rm day}$ (dayside-redistribution) emission model. For each target we report the ambiguity type (geometric or timing), the combined ambiguity probability $P_{\rm amb}$, the timing uncertainty $\sigma_T$ in absolute and eclipse-duration-normalised form, the number of Ariel eclipse observations $N_{\rm int}$, and a compact per-instrument confirmability flag (T/C/P/A for TESS, CHEOPS, PLATO-in-LOPS2, and Pandora). The dagger symbol ($^{\dagger}$) marks the systems with RV data and a catalogued circular orbit described in Section~\ref{sec:rv_circular}, whose timing uncertainties under the population prior are therefore conservative upper bounds.

\input{tables/Feasible_Targets_Full.tex}

\clearpage
\section{Eclipse Depth Validation}
\label{app:depth_validation}

This appendix provides the empirical basis for two claims made in the main text: the choice of $T_{\rm day}$ over $T_{\rm eq}$ as the fiducial thermal emission model (Section~\ref{sec:depth_framework}, paragraph following Equation~\ref{eq:thermal_depth}), and the ${\sim}35\%$ single-eclipse SNR underestimation discussed for the measured TESS stacks (Section~\ref{sec:tess}).

We validate our eclipse depth predictions by comparing against 14 published optical-band measurements from the NASA Exoplanet Archive. Starting from 23 targets with literature eclipse depths, we exclude 7 infrared measurements (Spitzer, JWST, ground $K_s$) that are not comparable to our optical predictions, one upper limit (GPX-1b; \citealt{benni_gpx1_2021}), and one erroneous archive entry (KOI-13b). For each remaining target, we match predictions to the closest available instrument bandpass: TESS predictions for Kepler and ground $z$-band measurements, CHEOPS predictions for CHEOPS measurements. Table~\ref{tab:depth_validation} presents the results sorted by $T_{\rm day}$ ratio.

\input{tables/Eclipse_Depth_Validation.tex}

\twocolumn
\clearpage

% Don't change these lines
\bsp	% typesetting comment
\label{lastpage}
\end{document}

%% file: tables/Instrument_Comparison.tex
\begin{table*}
\caption{Instrument specifications and noise models used for eclipse detectability calculations.
TESS uses empirical CDPP from the SPOC pipeline with ticgen polynomial fallback;
CHEOPS uses the digitized performance curve from \citet{cabrera_plato_2021}; PLATO uses per-target noise from tPIC2.2 \citep{2026arXiv260403369M};
Pandora uses the full numerical noise budget from \citet{barclay_pandora_2025}.
PLATO feasibility is restricted to the LOPS2 long-duration observation field.}
\label{tab:instrument_comparison}
\centering
\resizebox{\ifdim\width>\linewidth\linewidth\else\width\fi}{!}{%
\begin{tabular}{lcccc}
\toprule
Parameter & TESS & CHEOPS & PLATO & Pandora \\
\midrule
Type & Survey & Single-target & Survey & Single-target \\
Status & Operational & Operational & Launch 2027 & Operational \\
Aperture & $4\times10.5$ cm & 30 cm & $24\times12$ cm & 44 cm \\
Effective area (cm$^2$)$^b$ & 69 (per cam) & 707 & 2714 (24 cam) & 1188 \\
Bandpass ($\mu$m) & 0.57--1.06 & 0.33--1.10 & 0.50--1.00 & 0.80--1.60 \\
$\lambda_{\rm eff}$ ($\mu$m) & 0.80 & 0.64 & 0.69 & 1.30 \\
Magnitude band & $T$ & $V$ & $V$ & $J$ \\
Response curve & Official v2.0 & pycheops/ESA & Jannsen+2024 & pandorasat v0.12.6 \\
\midrule
Noise model & CDPP (empirical) & Cabrera+2021 & tPIC2.2 & Numerical \\
Floor (ppm/$\sqrt{\rm hr}$) & $\sim$60 (sys.) & 20 & incl. & --- \\
$\sigma$ at $m{=}11$ (ppm/$\sqrt{\rm hr}$) & $\sim$200 & 60 & $\sim$39 & $\sim$50$^a$ \\
Orbit & HEO (13.7 d) & LEO 700 km & L2 & LEO 600 km \\
Duty cycle & $\sim$75\%  & 55\% & 93\% & 60\% \\
\midrule
Observation strategy & Sector (27.4 d) & Per-proposal & 2-year stare (LOPS2) & Per-proposal \\
Feasibility criterion & SNR $\geq$ 5 & $N_{\rm obs} \leq 20$ & SNR $\geq$ 5 (FOV) & $N_{\rm obs} \leq 20$ \\
\bottomrule
\end{tabular}%
}

\vspace{3pt}
\begin{minipage}{\textwidth}
\footnotesize
$^a$ Approximate, for $J{=}11$ with 2-hr eclipse duration.\\
$^b$ Geometric collecting area for CHEOPS and PLATO; throughput-weighted effective area for TESS (per camera) and Pandora.
\end{minipage}
\end{table*}

%% file: tables/Cross_Instrument_Summary.tex
\begin{table}
\caption{Number of high-priority unconfirmed ambiguous targets ($N_{\rm int} \leq 10$)
confirmable by each instrument, using the dayside-redistribution ($T_{\rm day}$) temperature model.
Survey instruments (TESS, PLATO) require total stacked SNR $\geq$ 5; single-target instruments
(CHEOPS, Pandora) require $N_{\rm obs} \leq 20$ eclipses for 5$\sigma$ detection.
PLATO counts are restricted to targets within the LOPS2 field of view.
Of the 256 high-priority ambiguous targets, 154 (60\%) are confirmable by at least one instrument.}
\label{tab:cross_instrument_summary}
\centering
\begin{tabular}{lccc}
\toprule
Instrument & Total & Geometric & Timing \\
\midrule
TESS & 4 & 1 & 3 \\
CHEOPS & 20 & 8 & 12 \\
PLATO (FOV) & 10 & 4 & 6 \\
Pandora & 154 & 37 & 117 \\
\midrule
Any instrument & 154 & 37 & 117 \\
No instrument & 102 & --- & --- \\
\bottomrule
\end{tabular}
\end{table}

%% file: tables/Top_Candidates.tex
\begin{table*}
\caption{High-value ambiguous targets confirmable by two or more instruments
($N_{\rm int} \leq 10$, $T_{\rm day}$ model). Type: G = geometric ambiguity,
T = timing ambiguity.
$P_{\rm amb}$: combined grazing + false eclipse probability.
$\sigma_T$: combined eclipse timing uncertainty (hours).
$\sigma_T / t_{E14}$: timing uncertainty relative to eclipse duration;
values $>1$ indicate timing-ambiguous targets.
TESS and PLATO columns show stacked SNR (all sectors / 2-year);
CHEOPS and Pandora columns show $N_{\rm obs}$ required for 5$\sigma$ detection.
TESS values below the detection threshold (SNR $< 5$) are shown in italics.
PLATO is reported only for targets within the LOPS2 field of view.
$t_{E14}$: catalogue eclipse duration (MCS), not propagated through the MCMC.
$^{\dagger}$Catalogued circular orbit with RV data (see Section~\ref{sec:rv_circular}).}
\label{tab:top_candidates}
\centering
\footnotesize
\begin{tabular}{llrrrr crrrcccc}
\toprule
Planet & Type & $P_{\rm amb}$ & $\sigma_T$ & $t_{E14}$ & $\sigma_T/t_{E14}$ & Tier & $V$ & $N_{\rm int}$ & $N_{\rm inst}$ & TESS & CHEOPS & PLATO & Pandora \\
 & & & (hr) & (hr) & & & (mag) & & & (SNR) & ($N_{\rm obs}$) & (SNR) & ($N_{\rm obs}$) \\
\midrule
KELT-14b$^{\dagger}$ & G & 0.25 & 2.2 & 2.1 & 1.0 & 3 & 11.0 & 2 & 4 & 8.2 & 5 & 87.8 & 1 \\
HATS-70b$^{\dagger}$ & T & 0.00 & 6.3 & 3.7 & 1.7 & 1 & 12.2 & 2 & 3 & \textit{2.1} & 6 & 26.4 & 1 \\
KELT-17b$^{\dagger}$ & T & 0.00 & 3.9 & 3.5 & 1.1 & 3 & 9.2 & 1 & 3 & 6.5 & 3 & --- & 1 \\
KELT-23Ab$^{\dagger}$ & T & 0.00 & 2.9 & 2.4 & 1.2 & 3 & 10.3 & 1 & 3 & 6.5 & 11 & --- & 1 \\
TOI-1516b$^{\dagger}$ & T & 0.00 & 6.8 & 2.8 & 2.4 & 3 & 10.9 & 2 & 3 & 5.1 & 7 & --- & 1 \\
GPX-1b$^{\dagger}$ & G & 0.26 & 5.1 & 2.1 & 2.4 & 2 & 12.3 & 3 & 2 & \textit{0.6} & 15 & --- & 1 \\
HAT-P-56b$^{\dagger}$ & G & 0.30 & 3.8 & 2.3 & 1.7 & 3 & 10.8 & 2 & 2 & \textit{1.2} & 17 & --- & 1 \\
HAT-P-60b$^{\dagger}$ & T & 0.00 & 6.3 & 5.1 & 1.2 & 3 & 9.7 & 2 & 2 & \textit{1.2} & 12 & --- & 1 \\
HAT-P-69b$^{\dagger}$ & T & 0.00 & 17.1 & 5.1 & 3.3 & 3 & 9.8 & 2 & 2 & \textit{1.6} & 9 & --- & 1 \\
KELT-12b$^{\dagger}$ & T & 0.01 & 6.5 & 5.8 & 1.1 & 3 & 10.6 & 2 & 2 & \textit{1.3} & 18 & --- & 1 \\
KELT-15b$^{\dagger}$ & T & 0.00 & 4.2 & 4.1 & 1.0 & 3 & 11.4 & 2 & 2 & \textit{2.1} & 38 & 15.4 & 1 \\
KELT-19Ab$^{\dagger}$ & T & 0.00 & 5.8 & 4.4 & 1.3 & 3 & 9.9 & 1 & 2 & \textit{2.0} & 6 & --- & 1 \\
KELT-21b$^{\dagger}$ & T & 0.00 & 4.6 & 4.1 & 1.1 & 3 & 10.5 & 2 & 2 & \textit{2.9} & 7 & --- & 1 \\
KELT-4Ab$^{\dagger}$ & T & 0.00 & 4.0 & 3.5 & 1.1 & 3 & 10.0 & 1 & 2 & \textit{2.6} & 4 & --- & 1 \\
KELT-8b & G & 0.14 & 2.4 & 3.5 & 0.7 & 3 & 10.8 & 1 & 2 & \textit{1.0} & 9 & --- & 1 \\
KOI-7368b & G & 0.37 & 23.2 & 12.9 & 1.8 & 2 & 13.0 & 5 & 2 & \textit{0.4} & 17 & --- & 1 \\
NGTS-33b$^{\dagger}$ & T & 0.06 & 9.2 & 2.6 & 3.5 & 2 & 11.6 & 2 & 2 & \textit{0.6} & 21 & 22.2 & 1 \\
TOI-163b$^{\dagger}$ & T & 0.00 & 5.3 & 4.4 & 1.2 & 2 & 11.5 & 2 & 2 & \textit{1.6} & 84 & 6.2 & 2 \\
TOI-1789b$^{\dagger}$ & G & 0.63 & 4.0 & 2.3 & 1.7 & 3 & 9.7 & 2 & 2 & \textit{2.2} & 12 & --- & 1 \\
TOI-1937Ab$^{\dagger}$ & G & 0.35 & 2.0 & 1.4 & 1.5 & 2 & 13.2 & 3 & 2 & \textit{2.9} & 22 & 44.0 & 1 \\
TOI-1994b & G & 0.12 & 3.7 & 6.2 & 0.6 & 2 & 10.5 & 4 & 2 & \textit{1.1} & 16 & --- & 1 \\
TOI-2818b$^{\dagger}$ & T & 0.00 & 5.2 & 3.8 & 1.4 & 2 & 11.9 & 2 & 2 & \textit{0.3} & 178 & 5.2 & 5 \\
TOI-640b & G & 0.16 & 5.8 & 3.5 & 1.7 & 3 & 10.5 & 2 & 2 & \textit{1.2} & 29 & 16.6 & 1 \\
WASP-119b$^{\dagger}$ & T & 0.08 & 3.4 & 3.0 & 1.2 & 3 & 12.3 & 2 & 2 & \textit{3.3} & 62 & 9.1 & 1 \\
WASP-168b$^{\dagger}$ & G & 0.73 & 5.4 & 2.2 & 2.5 & 2 & 12.1 & 2 & 2 & \textit{0.3} & 277 & 6.6 & 5 \\
WASP-173Ab$^{\dagger}$ & T & 0.00 & 4.3 & 2.4 & 1.8 & 3 & 11.1 & 2 & 2 & \textit{3.1} & 6 & --- & 1 \\
WASP-187b$^{\dagger}$ & T & 0.01 & 6.8 & 5.9 & 1.1 & 3 & 10.3 & 2 & 2 & \textit{0.8} & 13 & --- & 1 \\
WASP-93b$^{\dagger}$ & G & 0.59 & 3.7 & 2.2 & 1.6 & 3 & 11.1 & 2 & 2 & \textit{2.3} & 12 & --- & 1 \\
\bottomrule
\end{tabular}
\end{table*}

%% file: tables/Pandora_Crossmatch.tex
% Cross-match between Pandora official target list and our Pandora-detectable targets
\begin{table}
\centering
\caption{Cross-match between Pandora's official target list and our Pandora-detectable Ariel targets. Pandora's official list contains 376 targets ranked by the Stellar Density Metric (SDM) for atmospheric characterization, with the top 20 designated as primary targets and ranks 21--40 as secondary targets. Of our 338 Pandora-detectable Ariel targets (based on eclipse SNR), only 18 appear in Pandora's official list, demonstrating the complementary nature of eclipse confirmation vs. atmospheric characterization science.}
\label{tab:pandora_crossmatch}
\begin{tabular}{lcc}
\hline
Category & Count & Percentage \\
\hline
\multicolumn{3}{l}{\textbf{Pandora Official List (376 targets)}} \\
\quad In Ariel sample (808 targets) & 149 & 39.6\% \\
\quad In Ariel Pandora-detectable (338 targets) & 18 & 4.8\% \\
\quad Not in Ariel sample & 227 & 60.4\% \\[0.5em]

\multicolumn{3}{l}{\textbf{Ariel Pandora-Detectable (338 targets)}} \\
\quad In Pandora official list & 18 & 5.3\% \\
\quad Only in Ariel (not in Pandora official) & 320 & 94.7\% \\[0.5em]

\multicolumn{3}{l}{\textbf{Overlapping Targets by Pandora Rank}} \\
\quad Top 20 (Primary targets) & 3 & -- \\
\quad Top 40 (Primary + Secondary) & 3 & -- \\
\quad Ranks 41--376 (Extended list) & 15 & -- \\
\hline
\end{tabular}
\end{table}

%% file: tables/Pandora_Overlap_Targets.tex
% The 18 overlapping targets between Pandora official list and our Pandora-detectable targets
\begin{table*}
\centering
\caption{The 18 overlapping targets between Pandora's official 376-target list and our 338 Pandora-detectable Ariel targets. 16 of the 18 are high-priority Ariel targets ($N_{\rm int} \leq 10$). The Pandora Rank indicates position in Pandora's SDM-ordered target list, where ranks 1--20 are primary targets, 21--40 are secondary targets, and 41+ are extended list targets. Our Pandora Single-Event SNR and $N_{\rm obs}$ are computed for eclipse detection using the NIRDA noise model (Section~\ref{sec:pandora}). Published eclipse: an eclipse detection is already reported in the literature (Section~\ref{sec:synthesis}).}
\label{tab:pandora_overlap_targets}
\begin{tabular}{lccccccc}
\hline
Planet & Pandora & Pandora & $N_{\rm obs}$ & Ariel & Geom. & Timing & Published \\
Name & Rank & SNR$_{\rm single}$ & (5$\sigma$) & $N_{\rm int}$ & Ambig. & Ambig. & eclipse \\
\hline
WASP-69\,b     & 2   & 1.72 & 8.4 & 2 & No & Yes & Yes \\
WASP-177\,b    & 6   & 1.91 & 6.8 & 2 & Yes & No & No \\
WASP-52\,b     & 8   & 3.90 & 1.6 & 2 & No & Yes & Yes \\
WASP-140\,b    & 41  & 5.98 & 0.7 & 1 & Yes & No & Yes \\
TrES-1\,b      & 46  & 1.42 & 12.5 & 2 & No & Yes & Yes \\
K2-31\,b       & 49  & 6.52 & 0.6 & 2 & No & No & No \\
WASP-2\,b      & 54  & 2.79 & 3.2 & 2 & No & Yes & Yes \\
Qatar-1\,b     & 76  & 3.84 & 1.7 & 2 & No & Yes & Yes \\
WASP-43\,b     & 83  & 9.42 & 0.3 & 1 & No & Yes & Yes \\
K2-141\,b      & 115 & 1.60 & 9.8 & --- & No & No & No \\
WASP-91\,b     & 118 & 1.42 & 12.3 & 2 & No & Yes & No \\
Qatar-2\,b     & 140 & 2.75 & 3.3 & 2 & No & No & Yes \\
WASP-10\,b     & 151 & 1.30 & 14.9 & 2 & No & No & Yes \\
K2-39\,b       & 207 & 2.02 & 6.1 & 4 & No & No & No \\
TOI-431\,b     & 270 & 1.21 & 17.1 & 12 & No & No & Yes \\
KOI-7368\,b    & 283 & 7.38 & 0.5 & 5 & Yes & No & No \\
HAT-P-20\,b    & 290 & 1.30 & 14.8 & 2 & No & No & No \\
Kepler-91\,b   & 328 & 2.41 & 4.3 & 4 & No & No & No \\
\hline
\end{tabular}
\begin{flushleft}
\textit{Note:} 3 overlapping targets are in Pandora's top-20 primary list (WASP-69\,b, WASP-177\,b, WASP-52\,b). WASP-43\,b has the highest eclipse SNR among overlaps but ranks 83rd in Pandora's list, likely due to extensive prior atmospheric characterization making it lower priority for new observations.
\end{flushleft}
\end{table*}

%% file: tables/RE_Hyperparameters.tex
\begin{tabular*}{\textwidth}{@{\extracolsep\fill}lcccccc}
\toprule
Mass Range & Period Range & $N_{\rm targets}$ & $N_{\rm pop}$ & $\alpha$ & $\lambda$ & $\sigma$ \\
$(M_{\oplus})$ & (days) & & & & & \\
\midrule
$<$10 & $<$1 & 23 & 5 & 0.000 & 3.96 & 0.041 \\
$<$10 & 1--10 & 106 & 44 & 0.809 & 8.90 & 0.039 \\
$<$10 & 10--100 & 59 & 26 & 0.069 & 2.63 & 0.038 \\
10--30 & 1--10 & 57 & 26 & 0.723 & 10.00 & 0.260 \\
10--30 & 10--100 & 39 & 15 & 0.093 & 10.00 & 0.109 \\
30--100 & 1--10 & 59 & 22 & 0.219 & 6.30 & 0.051 \\
30--100 & 10--100 & 26 & 18 & 0.935 & 5.04 & 0.182 \\
100--1000 & 1--10 & 355 & 85 & 0.424 & 10.00 & 0.035 \\
100--1000 & 10--100 & 30 & 26 & 0.389 & 10.00 & 0.296 \\
$>$1000 & 1--10 & 40 & 28 & 0.800 & 10.00 & 0.425 \\
$>$1000 & 10--100 & 5 & 5 & 0.256 & 10.00 & 0.497 \\
\bottomrule
\end{tabular*}

%% file: tables/Feasible_Targets_Full.tex
{\normalsize
\setlength{\LTcapwidth}{\textwidth}
\begin{longtable}{llrrrrl@{\hskip 6pt}llrrrrl}
\caption{All 154 high-priority ambiguous targets confirmable by at least one
instrument ($N_{\rm int} \leq 10$, $T_{\rm day}$ model).
Type: G = geometric, T = timing.
$P_{\rm amb}$: combined grazing + false eclipse probability.
$\sigma_T$: combined eclipse timing uncertainty (hours).
$\sigma_T / t_{E14}$: timing uncertainty relative to eclipse duration.
Inst flags: T = TESS, C = CHEOPS, P = PLATO (FOV), A = Pandora.
$^{\dagger}$Catalogued circular orbit with RV data (see Section~\ref{sec:rv_circular}).}
\label{tab:feasible_full}\\
\toprule
Planet & Type & $P_{\rm amb}$ & $\sigma_T$ & $\sigma_T/t_{E14}$ & $N_{\rm int}$ & Inst & Planet & Type & $P_{\rm amb}$ & $\sigma_T$ & $\sigma_T/t_{E14}$ & $N_{\rm int}$ & Inst \\
\midrule
\endfirsthead
\multicolumn{14}{l}{\textit{Table~\ref{tab:feasible_full} continued from previous page}}\\
\toprule
Planet & Type & $P_{\rm amb}$ & $\sigma_T$ & $\sigma_T/t_{E14}$ & $N_{\rm int}$ & Inst & Planet & Type & $P_{\rm amb}$ & $\sigma_T$ & $\sigma_T/t_{E14}$ & $N_{\rm int}$ & Inst \\
\midrule
\endhead
\midrule
\multicolumn{14}{r}{\textit{Continued on next page}}\\
\endfoot
\bottomrule
\endlastfoot
KELT-14b$^{\dagger}$ & G & 0.25 & 2.2 & 1.0 & 2 & TCPA & TOI-2587Ab$^{\dagger}$ & T & 0.01 & 9.4 & 2.3 & 7 & A \\
HATS-70b$^{\dagger}$ & T & 0.00 & 6.3 & 1.7 & 2 & CPA & TOI-2842b$^{\dagger}$ & T & 0.05 & 4.6 & 1.8 & 8 & A \\
KELT-17b$^{\dagger}$ & T & 0.00 & 3.9 & 1.1 & 1 & TCA & TOI-2969b$^{\dagger}$ & T & 0.05 & 2.3 & 1.5 & 2 & A \\
KELT-23Ab$^{\dagger}$ & T & 0.00 & 2.9 & 1.2 & 1 & TCA & TOI-2977b$^{\dagger}$ & T & 0.00 & 3.0 & 1.0 & 2 & A \\
TOI-1516b$^{\dagger}$ & T & 0.00 & 6.8 & 2.4 & 2 & TCA & TOI-3023b$^{\dagger}$ & T & 0.00 & 5.3 & 1.1 & 2 & A \\
GPX-1b$^{\dagger}$ & G & 0.26 & 5.1 & 2.4 & 3 & CA & TOI-3071b$^{\dagger}$ & T & 0.00 & 2.3 & 1.1 & 4 & A \\
HAT-P-56b$^{\dagger}$ & G & 0.30 & 3.8 & 1.7 & 2 & CA & TOI-3321b & T & 0.00 & 6.2 & 1.4 & 2 & A \\
HAT-P-60b$^{\dagger}$ & T & 0.00 & 6.3 & 1.2 & 2 & CA & TOI-3688Ab$^{\dagger}$ & T & 0.00 & 4.4 & 1.3 & 4 & A \\
HAT-P-69b$^{\dagger}$ & T & 0.00 & 17.1 & 3.3 & 2 & CA & TOI-3807b$^{\dagger}$ & G & 0.87 & 3.7 & 1.9 & 2 & A \\
KELT-12b$^{\dagger}$ & T & 0.01 & 6.5 & 1.1 & 2 & CA & TOI-3819b$^{\dagger}$ & T & 0.03 & 4.4 & 1.6 & 10 & A \\
KELT-15b$^{\dagger}$ & T & 0.00 & 4.2 & 1.0 & 2 & PA & TOI-3912b$^{\dagger}$ & T & 0.00 & 4.6 & 1.3 & 5 & A \\
KELT-19Ab$^{\dagger}$ & T & 0.00 & 5.8 & 1.3 & 1 & CA & TOI-4087b$^{\dagger}$ & T & 0.00 & 4.3 & 1.4 & 3 & A \\
KELT-21b$^{\dagger}$ & T & 0.00 & 4.6 & 1.1 & 2 & CA & TOI-4153b & T & 0.00 & 6.1 & 1.4 & 2 & A \\
KELT-4Ab$^{\dagger}$ & T & 0.00 & 4.0 & 1.1 & 1 & CA & TOI-4463Ab$^{\dagger}$ & G & 0.40 & 3.9 & 2.1 & 2 & A \\
KELT-8b & G & 0.14 & 2.4 & 0.7 & 1 & CA & TOI-4791b$^{\dagger}$ & T & 0.00 & 5.7 & 1.7 & 4 & A \\
KOI-7368b & G & 0.37 & 23.2 & 1.8 & 5 & CA & TOI-615b$^{\dagger}$ & T & 0.00 & 6.0 & 1.4 & 2 & A \\
NGTS-33b$^{\dagger}$ & T & 0.06 & 9.2 & 3.5 & 2 & PA & TOI-622b$^{\dagger}$ & T & 0.03 & 11.4 & 2.9 & 3 & A \\
TOI-163b$^{\dagger}$ & T & 0.00 & 5.3 & 1.2 & 2 & PA & TOI-858Bb$^{\dagger}$ & T & 0.00 & 4.2 & 1.2 & 2 & A \\
TOI-1789b$^{\dagger}$ & G & 0.63 & 4.0 & 1.7 & 2 & CA & TOI-905b & G & 0.37 & 2.8 & 1.4 & 2 & A \\
TOI-1937Ab$^{\dagger}$ & G & 0.35 & 2.0 & 1.5 & 3 & PA & TrES-5b$^{\dagger}$ & T & 0.00 & 2.0 & 1.1 & 4 & A \\
TOI-1994b & G & 0.12 & 3.7 & 0.6 & 4 & CA & WASP-113b$^{\dagger}$ & T & 0.01 & 6.1 & 1.4 & 3 & A \\
TOI-2818b$^{\dagger}$ & T & 0.00 & 5.2 & 1.4 & 2 & PA & WASP-116b$^{\dagger}$ & T & 0.00 & 8.8 & 1.6 & 7 & A \\
TOI-640b & G & 0.16 & 5.8 & 1.7 & 2 & PA & WASP-118b$^{\dagger}$ & T & 0.00 & 5.5 & 1.1 & 2 & A \\
WASP-119b$^{\dagger}$ & T & 0.08 & 3.4 & 1.2 & 2 & PA & WASP-123b$^{\dagger}$ & T & 0.00 & 3.9 & 1.3 & 2 & A \\
WASP-168b$^{\dagger}$ & G & 0.73 & 5.4 & 2.5 & 2 & PA & WASP-124b$^{\dagger}$ & T & 0.03 & 4.4 & 1.7 & 6 & A \\
WASP-173Ab$^{\dagger}$ & T & 0.00 & 4.3 & 1.8 & 2 & CA & WASP-126b$^{\dagger}$ & T & 0.00 & 5.8 & 1.7 & 3 & A \\
WASP-187b$^{\dagger}$ & T & 0.01 & 6.8 & 1.1 & 2 & CA & WASP-135b$^{\dagger}$ & T & 0.09 & 1.8 & 1.1 & 2 & A \\
WASP-93b$^{\dagger}$ & G & 0.59 & 3.7 & 1.6 & 2 & CA & WASP-136b$^{\dagger}$ & T & 0.00 & 7.0 & 1.4 & 2 & A \\
CoRoT-36b$^{\dagger}$ & T & 0.00 & 7.3 & 1.9 & 3 & A & WASP-138b$^{\dagger}$ & T & 0.00 & 4.9 & 1.3 & 5 & A \\
Gaia-2b$^{\dagger}$ & G & 0.11 & 4.9 & 2.0 & 2 & A & WASP-141b$^{\dagger}$ & T & 0.00 & 4.3 & 1.2 & 6 & A \\
HAT-P-28b & T & 0.00 & 3.9 & 1.3 & 4 & A & WASP-142b$^{\dagger}$ & T & 0.05 & 2.7 & 1.0 & 4 & A \\
HAT-P-39b$^{\dagger}$ & T & 0.00 & 4.5 & 1.1 & 4 & A & WASP-145Ab$^{\dagger}$ & G & 0.75 & 2.3 & 2.9 & 2 & A \\
HAT-P-42b$^{\dagger}$ & T & 0.05 & 6.0 & 1.5 & 4 & A & WASP-153b$^{\dagger}$ & T & 0.00 & 4.4 & 1.1 & 4 & A \\
HAT-P-45b & T & 0.00 & 3.7 & 1.0 & 2 & A & WASP-155b$^{\dagger}$ & T & 0.00 & 4.1 & 1.3 & 4 & A \\
HAT-P-46b & G & 0.22 & 12.4 & 3.7 & 3 & A & WASP-158b$^{\dagger}$ & T & 0.00 & 4.6 & 1.3 & 10 & A \\
HAT-P-50b$^{\dagger}$ & T & 0.00 & 4.1 & 1.1 & 4 & A & WASP-161b$^{\dagger}$ & T & 0.00 & 7.2 & 1.4 & 4 & A \\
HAT-P-58b$^{\dagger}$ & T & 0.00 & 5.0 & 1.2 & 4 & A & WASP-164b$^{\dagger}$ & G & 0.12 & 2.3 & 1.4 & 3 & A \\
HAT-P-59b$^{\dagger}$ & T & 0.07 & 5.4 & 2.3 & 5 & A & WASP-165b$^{\dagger}$ & T & 0.07 & 4.5 & 1.1 & 7 & A \\
HAT-P-61b$^{\dagger}$ & T & 0.01 & 2.3 & 1.4 & 9 & A & WASP-169b$^{\dagger}$ & T & 0.00 & 7.3 & 1.2 & 7 & A \\
HAT-P-62b$^{\dagger}$ & T & 0.00 & 3.6 & 1.1 & 4 & A & WASP-170b$^{\dagger}$ & T & 0.00 & 3.0 & 1.5 & 4 & A \\
HAT-P-64b$^{\dagger}$ & T & 0.00 & 5.2 & 1.1 & 3 & A & WASP-171b$^{\dagger}$ & T & 0.00 & 5.1 & 1.1 & 5 & A \\
HATS-1b & G & 0.13 & 14.0 & 5.5 & 2 & A & WASP-172b$^{\dagger}$ & T & 0.00 & 7.0 & 1.3 & 3 & A \\
HATS-27b$^{\dagger}$ & T & 0.00 & 6.0 & 1.2 & 7 & A & WASP-174b$^{\dagger}$ & G & 0.88 & 5.7 & 2.7 & 4 & A \\
HATS-30b$^{\dagger}$ & T & 0.00 & 4.1 & 1.5 & 4 & A & WASP-175b$^{\dagger}$ & T & 0.01 & 4.0 & 1.5 & 8 & A \\
HATS-33b$^{\dagger}$ & T & 0.00 & 3.2 & 1.2 & 2 & A & WASP-176b$^{\dagger}$ & T & 0.00 & 5.3 & 1.0 & 3 & A \\
HATS-39b$^{\dagger}$ & T & 0.01 & 6.0 & 1.6 & 9 & A & WASP-177b$^{\dagger}$ & G & 0.84 & 3.9 & 2.4 & 2 & A \\
HATS-3b$^{\dagger}$ & T & 0.00 & 4.9 & 1.3 & 2 & A & WASP-180Ab$^{\dagger}$ & T & 0.00 & 4.4 & 1.4 & 2 & A \\
HATS-51b$^{\dagger}$ & T & 0.01 & 4.3 & 1.1 & 2 & A & WASP-184b$^{\dagger}$ & T & 0.00 & 7.0 & 1.5 & 9 & A \\
HATS-56b$^{\dagger}$ & T & 0.00 & 5.6 & 1.2 & 2 & A & WASP-186b & G & 0.39 & 45.1 & 16.1 & 3 & A \\
HATS-57b$^{\dagger}$ & T & 0.00 & 7.7 & 3.1 & 3 & A & WASP-188b$^{\dagger}$ & T & 0.00 & 7.6 & 1.7 & 8 & A \\
HATS-58Ab$^{\dagger}$ & T & 0.00 & 5.3 & 1.7 & 5 & A & WASP-190b$^{\dagger}$ & T & 0.00 & 6.9 & 1.5 & 9 & A \\
HATS-60b$^{\dagger}$ & T & 0.00 & 4.7 & 1.2 & 7 & A & WASP-192b$^{\dagger}$ & G & 0.23 & 3.8 & 1.6 & 7 & A \\
HATS-64b$^{\dagger}$ & T & 0.00 & 6.4 & 1.1 & 8 & A & WASP-193b & T & 0.00 & 12.6 & 2.9 & 5 & A \\
HATS-65b$^{\dagger}$ & T & 0.00 & 4.0 & 1.4 & 3 & A & WASP-194b$^{\dagger}$ & G & 0.21 & 4.2 & 1.7 & 4 & A \\
HATS-68b$^{\dagger}$ & T & 0.00 & 4.8 & 1.4 & 8 & A & WASP-197b$^{\dagger}$ & T & 0.00 & 6.9 & 1.2 & 4 & A \\
K2-107b$^{\dagger}$ & G & 0.12 & 4.5 & 1.4 & 6 & A & WASP-20b$^{\dagger}$ & T & 0.01 & 8.6 & 2.5 & 2 & A \\
K2-34b$^{\dagger}$ & G & 0.24 & 4.2 & 1.7 & 2 & A & WASP-25b$^{\dagger}$ & T & 0.00 & 4.8 & 1.7 & 3 & A \\
K2-370b & G & 0.56 & 8.4 & 4.3 & 5 & A & WASP-31b$^{\dagger}$ & T & 0.06 & 4.4 & 1.6 & 2 & A \\
KELT-10b$^{\dagger}$ & T & 0.00 & 5.3 & 1.4 & 2 & A & WASP-37b$^{\dagger}$ & T & 0.00 & 4.7 & 1.5 & 5 & A \\
KELT-6b & T & 0.00 & 25.3 & 3.5 & 3 & A & WASP-41b$^{\dagger}$ & T & 0.00 & 4.0 & 1.5 & 2 & A \\
KPS-1b$^{\dagger}$ & G & 0.11 & 2.2 & 1.3 & 3 & A & WASP-44b$^{\dagger}$ & T & 0.00 & 3.1 & 1.4 & 6 & A \\
Kepler-435b & T & 0.00 & 11.0 & 1.0 & 10 & A & WASP-55b$^{\dagger}$ & T & 0.00 & 5.8 & 1.6 & 3 & A \\
NGTS-24b$^{\dagger}$ & G & 0.11 & 4.6 & 1.6 & 3 & A & WASP-58b$^{\dagger}$ & T & 0.08 & 6.4 & 1.7 & 2 & A \\
NGTS-2b$^{\dagger}$ & T & 0.00 & 5.7 & 1.2 & 2 & A & WASP-61b$^{\dagger}$ & T & 0.00 & 5.0 & 1.3 & 5 & A \\
Qatar-5b$^{\dagger}$ & T & 0.00 & 9.5 & 3.3 & 5 & A & WASP-66b$^{\dagger}$ & T & 0.00 & 5.3 & 1.2 & 3 & A \\
Qatar-8b$^{\dagger}$ & T & 0.00 & 4.6 & 1.2 & 2 & A & WASP-68b$^{\dagger}$ & T & 0.00 & 6.7 & 1.3 & 2 & A \\
TIC46432937b$^{\dagger}$ & G & 0.70 & 4.5 & 3.7 & 2 & A & WASP-70Ab$^{\dagger}$ & T & 0.01 & 4.8 & 1.4 & 2 & A \\
TOI-1194b & G & 0.23 & 2.8 & 1.7 & 5 & A & WASP-75b$^{\dagger}$ & G & 0.48 & 3.2 & 1.6 & 2 & A \\
TOI-1199b & G & 0.35 & 3.2 & 1.4 & 7 & A & WASP-81b$^{\dagger}$ & T & 0.00 & 3.6 & 1.0 & 2 & A \\
TOI-150.01 & T & 0.00 & 45.2 & 10.0 & 3 & A & WASP-85Ab$^{\dagger}$ & T & 0.00 & 3.6 & 1.4 & 2 & A \\
TOI-157b$^{\dagger}$ & T & 0.04 & 2.8 & 1.3 & 3 & A & WASP-88b$^{\dagger}$ & T & 0.00 & 6.2 & 1.0 & 2 & A \\
TOI-1601b & T & 0.00 & 6.9 & 1.1 & 3 & A & WASP-90b$^{\dagger}$ & G & 0.15 & 5.1 & 1.5 & 2 & A \\
TOI-169b$^{\dagger}$ & G & 0.52 & 3.0 & 1.8 & 6 & A & WASP-91b$^{\dagger}$ & T & 0.00 & 3.7 & 1.5 & 2 & A \\
TOI-1820b & G & 0.12 & 0.7 & 0.2 & 4 & A & WASP-92b$^{\dagger}$ & T & 0.00 & 2.9 & 1.0 & 3 & A \\
TOI-2154b & G & 0.79 & 13.3 & 6.1 & 2 & A & WASP-99b$^{\dagger}$ & T & 0.00 & 7.8 & 1.5 & 2 & A \\
TOI-2497b & T & 0.01 & 8.1 & 1.1 & 6 & A & XO-6b$^{\dagger}$ & T & 0.00 & 5.0 & 1.7 & 1 & A \\
TOI-2583Ab$^{\dagger}$ & T & 0.00 & 7.4 & 1.7 & 7 & A & XO-7b & T & 0.00 & 3.9 & 1.4 & 2 & A \\
\end{longtable}
}

%% file: tables/Eclipse_Depth_Validation.tex
\begin{table*}
\caption{Validation of predicted eclipse depths against published optical-band measurements.
Predictions use instrument-matched response curves (TESS for Kepler and ground $z$-band;
CHEOPS for CHEOPS measurements). Ratio is predicted/observed; values near 1.0 indicate
good agreement. Targets measured in infrared bands, upper limits, and erroneous archive
entries are excluded (see text).}
\label{tab:depth_validation}
\centering
\begin{tabular}{llrrrrrrl}
\toprule
Planet & Band & Lit. & $T_{\rm eq}$ pred. & $T_{\rm day}$ pred. & Ratio & Ratio & Ref. & Note \\
 & & (ppm) & (ppm) & (ppm) & ($T_{\rm eq}$) & ($T_{\rm day}$) & & \\
\midrule
MASCARA-1b  & CHEOPS   & 133.0 &  65.9 & 133.7 & 0.50 & 1.00 & \citet{hooton_mascara1_2022} & \\
TOI-1431b   & TESS     & 127.0 &  57.2 & 130.4 & 0.45 & 1.03 & \citet{addison_toi1431_2021} & \\
WASP-189b   & CHEOPS   &  87.9 &  46.2 &  95.8 & 0.53 & 1.09 & \citet{lendl_wasp189_2020} & \\
WASP-19b    & Ground $z$ & 480.0 & 268.1 & 544.8 & 0.56 & 1.13 & \citet{mancini_wasp19_2013} & \\
WASP-18b    & TESS     & 341.0 & 186.0 & 402.3 & 0.55 & 1.18 & \citet{shporer_wasp18_2019} & \\
TOI-1518b   & TESS     & 364.0 & 130.8 & 292.0 & 0.36 & 0.80 & \citet{cabot_toi1518_2021} & \\
Kepler-7b   & Kepler   &  41.5 &  18.2 &  29.1 & 0.44 & 0.70 & \citet{esteves_kepler_2015} & \\
Kepler-91b  & Kepler   &  35.0 &  12.7 &  24.8 & 0.36 & 0.71 & \citet{esteves_kepler_2015} & \\
Kepler-6b   & Kepler   &  11.1 &  16.9 &  23.0 & 1.53 & 2.07 & \citet{esteves_kepler_2015} & \\
Kepler-5b   & Kepler   &  18.6 &  19.6 &  35.1 & 1.05 & 1.89 & \citet{esteves_kepler_2015} & \\
HAT-P-7b    & Kepler   &  71.2 &  72.1 & 155.3 & 1.01 & 2.18 & \citet{esteves_kepler_2015} & \\
HAT-P-11b   & CHEOPS   &   7.0 &   1.5 &   1.5 & 0.22 & 0.22 & \citet{basilicata_hatp11_2024} & (a) \\
BD-14\,3065b & TESS    & 482.0 &  31.5 &  66.3 & 0.07 & 0.14 & \citet{subjak_bd14_2024} & (b) \\
TrES-2b     & Kepler   &   6.5 &  27.0 &  37.0 & 4.16 & 5.70 & \citet{barclay_tres2_2012} & (c) \\
\midrule
\multicolumn{5}{l}{Median ratio (all 14)} & 0.51 & 1.06 & & \\
\multicolumn{5}{l}{Within factor of 2 (all 14)} & 6/14 & 9/14 & & \\
\bottomrule
\multicolumn{9}{l}{\footnotesize (a) Warm Neptune; blackbody model underestimates atmospheric features.} \\
\multicolumn{9}{l}{\footnotesize (b) Possible thermal inversion amplifying eclipse signal beyond blackbody prediction.} \\
\multicolumn{9}{l}{\footnotesize (c) $A_g \approx 0.01$; our assumed $A_g = 0.1$ overestimates reflected light.} \\
\end{tabular}
\end{table*}